\documentclass[twoside,journal]{IEEEtran}
\usepackage{amsmath,amsfonts}
\usepackage{algorithm}
\usepackage{algorithmic}
\usepackage{xcolor}
\usepackage{graphicx}
\usepackage{subcaption}
\usepackage{booktabs}
\usepackage{cite}
\usepackage{hyperref}
\hypersetup{
	colorlinks = true,
	linkcolor = blue,
	urlcolor  = blue,
	citecolor = blue,
	anchorcolor = blue
}
\def\BibTeX{{\rm B\kern-.05em{\sc i\kern-.025em b}\kern-.08em
    T\kern-.1667em\lower.7ex\hbox{E}\kern-.125emX}}

\begin{document}
\title{Meta-IMSC: Implicit Masking-enhanced Fast-adaptation OFDM Semantic Communication System with Meta-learning}

\author{\IEEEauthorblockN{Mingtong Zhang,~\IEEEmembership{Member,~IEEE,}
			Haixia~Zhang,~\IEEEmembership{Senior~Member,~IEEE,}
			Dongfeng~Yuan,~\IEEEmembership{Senior~Member,~IEEE}\\
		}
\thanks{
	The authors are with the Institute of Intelligent Communication Technology, Shandong University, Jinan 250100, China, and also with the Shandong Key Laboratory of Intelligent Communication and Sensing-Computing Integration, Shandong University, Jinan 250061, China.}
	}

\maketitle

\begin{abstract}
Semantic communication emerges as a key enabling technology for the 6G vision, with orthogonal frequency-division multiplexing (OFDM) as a representative setting for its practical deployment. However, existing OFDM semantic communication schemes rely on explicit semantic importance estimation and ordering signaling, which incurs additional computation and signaling overhead. Meanwhile, channel adaptation in these schemes targets only large-scale variations such as the average signal-to-noise ratio (SNR), so performance degrades under small-scale characteristics changes such as in frequency selectivity and time selectivity. To address these two issues, we propose an implicit masking-enhanced fast-adaptation OFDM semantic communication system with meta-learning, named Meta-IMSC. Specifically, a novel implicit masking mechanism is designed that leverages the inherent subcarrier quality disparity in OFDM systems. By establishing a custom feature-to-subcarrier mapping rule, the encoder automatically learns to arrange semantic importance in a regular order through end-to-end training, achieving zero-overhead implicit importance awareness. Furthermore, a lightweight adapter-based meta-learning and online update framework is constructed for fast channel adaptation. This framework freezes the backbone network and performs both the meta-learning and the online update only on the adapter parameters, thereby enabling few-shot, low-cost adaptation to multi-dimensional variations in channel characteristics. Extensive simulation results demonstrate the effectiveness of the proposed Meta-IMSC scheme in enhancing semantic recovery performance and in adapting rapidly to channel variations.
\end{abstract}


\section{Introduction}
\IEEEPARstart{T}{he} sixth-generation (6G) wireless communication networks are expected to integrate artificial intelligence (AI) with ubiquitous connectivity, meeting the demands of emerging intelligent services such as digital twins and autonomous driving, which impose stringent requirements on transmission efficiency, latency, reliability, and semantic understanding~\cite{zhang2026artificial}. As a content-aware intelligent communication paradigm, semantic communication provides a new technical route toward meeting these demands: it shifts the focus from transmitting bits to conveying meaning, extracting and transmitting only the essential semantic information of the source message while ensuring its reliable reconstruction at the receiver~\cite{zhang2026towards}. Benefiting from the powerful representation capability of deep neural networks (DNNs), deep learning (DL)-based semantic communication achieves end-to-end optimization through deep joint source-channel coding (JSCC)~\cite{yang2023swinjscc}, directly mapping semantic features to transmission symbols with high efficiency and robustness in harsh channel conditions. These advantages position semantic communication as one of the key enabling technologies for the 6G vision.

Orthogonal frequency-division multiplexing (OFDM), with its high spectral efficiency and flexible resource allocation, has become the dominant physical-layer waveform in 5G and beyond, and serves as a foundation for practical semantic communication deployment~\cite{yoo2025bridging}. In frequency-selective fading environments, OFDM subcarriers experience drastic channel gain fluctuations that may differ by tens of decibels~\cite{goldsmith2005wireless}. Similarly, semantic symbols carry varying importance: critical symbols largely determine reconstruction fidelity, while non-critical ones have only marginal impact~\cite{zhou2025feature}. Matching high-importance semantic symbols to high-quality subcarriers can therefore substantially enhance semantic recovery performance. Early efforts have explored this integration path~\cite{park2025importance, liu2024ofdm,lyu2025vqvae, liu2025semantic, wang2024wireless}, focusing primarily on semantic importance awareness. However, existing methods explicitly quantify importance through auxiliary neural modules~\cite{park2025importance}, gradient-based metrics~\cite{liu2024ofdm,lyu2025vqvae}, or entropy models~\cite{liu2025semantic, wang2024wireless}. These methods incur non-negligible computation and signaling overhead to convey importance ordering.

Beyond the importance-awareness, the time-varying nature of wireless channels poses another key issue. User mobility, scenario switching, and the associated changes in the propagation environment lead to significant variations in both large-scale and small-scale channel characteristics~\cite{goldsmith2005wireless}. Existing channel-adaptive semantic communication schemes adapt primarily to the average received signal-to-noise ratio (SNR)~\cite{wu2022channel,li2025coarse,yang2023swinjscc, zhang2023predictive, wu2024mambajscc}, which essentially reflects large-scale channel characteristics~\cite{goldsmith2005wireless}. However, small-scale channel characteristics, including frequency selectivity, time selectivity, and path gain distributions, also vary considerably across different propagation environments~\cite{3gpp38901}. Even after channel equalization, variations in these small-scale characteristics shift the distribution of received semantic features, significantly degrading semantic recovery performance~\cite{lin2023channel}. To the best of our knowledge, this issue has not been addressed in existing works.

To address these issues, we design an implicit masking scheme that achieves zero-overhead implicit importance awareness, together with an adapter-based meta-learning and online update framework that enables rapid adaptation to diverse channel characteristics. These two advances jointly enhance semantic recovery performance and the system's adaptability to dynamic wireless environments

\subsection{Related Works and Motivations}
\textit{1) OFDM Semantic Communication and Importance Awareness:}
Early works extend JSCC schemes to OFDM systems without importance awareness, treating all semantic symbols equally and allocating them uniformly across subcarriers~\cite{yang2022ofdm, wu2022channel, lin2023channel}. These works demonstrate the feasibility of integrating OFDM with JSCC, yet subcarrier assignment remains entirely independent of information importance, meaning that key semantic information risks severe distortion when allocated to deep-fading subcarriers. To address this limitation, recent works seek to quantify semantic importance through explicit importance-aware techniques and match high-importance symbols to high-quality subcarriers, thereby enhancing semantic recovery performance. These explicit techniques fall into three categories. (a) Auxiliary neural module-based methods~\cite{xu2022adjscc,wang2022Performance,park2025importance}: Xu et al.~\cite{xu2022adjscc} and Wang et al.~\cite{wang2022Performance} construct attention modules to estimate the importance of feature vectors, while Park et al.~\cite{park2025importance} extract attention scores from a pre-trained vision Transformer model to quantify patch-level importance. (b) Gradient-based methods use the gradient magnitude of the training loss with respect to each semantic symbol as an importance indicator~\cite{zhou2025feature,liu2024ofdm,lyu2025vqvae,Sun2022deep}. (c) Entropy model-based methods evaluate information content via a learnable entropy model, assigning higher importance to symbols with higher estimated entropy~\cite{liu2025semantic,wang2024wireless}. All three share common drawbacks: additional computation, signaling overhead for conveying importance ordering, and limited generalization across data and channel distributions. Separately, mask-based implicit importance mechanisms have been developed for multi-rate JSCC transmission~\cite{zhang2023predictive,Zhang2025bidimensional}, where random masking of varying proportions enables a single model to support multiple rates. Importantly, these masking methods have been used exclusively for rate control and have yet to be combined with OFDM subcarrier quality differentiation. This gap is precisely what the proposed implicit masking mechanism addresses.

\textit{2) Channel-Adaptive Semantic Communication:}
Existing channel-adaptive semantic communication schemes primarily handle variations in average SNR by injecting SNR information as auxiliary input, through attention modules~\cite{zhang2023predictive,xu2022adjscc,wu2022channel}, SNR-conditioned multi-layer perceptron (MLP) modules~\cite{zhou2022adaptive,yang2023swinjscc}, or architecture-agnostic injection~\cite{wu2024mambajscc,bian2023deepjscc}, and by training models under randomly sampled SNR conditions. Nevertheless, these schemes remain confined to average SNR adaptation, overlooking multi-dimensional small-scale channel characteristics, which are particularly consequential in OFDM semantic communication where importance-aware subcarrier mapping hinges on the inter-subcarrier quality disparity created by frequency selectivity. While Lin et al.~\cite{lin2023channel} optimize multi-carrier power allocation to bridge additive white Gaussian noise (AWGN) and Rayleigh fading channels, this approach offers limited scalability to broader channel characteristics. In practice, when a single model must simultaneously handle multi-dimensional large- and small-scale channel variations, the resulting combinatorial parameter space becomes prohibitively large for any fixed-capacity network to perform optimally across all channel scenarios~\cite{akrout2023domain}. This points toward a paradigm shift from training a universal model to online model updating, where the model is rapidly tailored to the current channel statistics using a few training samples.

\textit{3) Meta-Learning for Wireless Communications:}
Meta-learning enables models to rapidly adapt to new tasks with only a small amount of data. Within this paradigm, model-agnostic meta-learning (MAML)~\cite{finn2017maml} is a representative algorithm that learns an optimal initialization such that a few gradient steps suffice to
adapt the model to any new task. MAML has been successfully applied to traditional communication tasks for rapid adaptation, including beamforming~\cite{yuan2021transfer}, beam alignment~\cite{samba2025mmwave}, and dynamic resource allocation~\cite{hou2023meta}, validating its few-shot channel adaptation capability. More recently, meta-learning has been explored in semantic communication for cross-data or cross-task adaptation~\cite{xie2025semantic,wei2026task,li2026curriculum}. Xie et al.~\cite{xie2025semantic} employ MAML to enable image semantic communication models to quickly adapt to new image categories, thereby improving model generalization. Wei et al.~\cite{wei2026task} train the semantic decoder via federated meta-learning for rapid adaptation to unknown downstream tasks. Despite these efforts, existing meta-learning studies in semantic communication pay little attention to adaptation across varying channel conditions. A key reason is that fine-tuning the entire model each time the channel changes incurs substantial computational overhead, rendering it impractical for resource-limited terminals. Addressing this limitation, Zhang et al.~\cite{zhang2025o2sc} adopted Reptile, a computationally lighter variant of MAML, for one-shot online training of a dedicated denoising module, restricting updates to that module to reduce adaptation complexity. Inspired by this, we combine meta-learning with partial parameter updates, fine-tuning only a small set of parameters, which substantially reduces computational overhead and makes online adaptation feasible on resource-constrained wireless terminals.

\subsection{Contributions}
This paper proposes a novel implicit masking-enhanced fast-adaptation OFDM semantic communication system with meta-learning, termed Meta-IMSC. The major contributions are summarized as follows:

\begin{itemize}
	\item We propose a simple yet effective implicit masking-enhanced OFDM semantic communication scheme that exploits the inherent channel quality disparity across subcarriers. By establishing a mapping rule that assigns foreground features to high-quality subcarriers, the encoder autonomously learns to arrange semantic importance in a regular order through end-to-end training, achieving zero-overhead implicit importance awareness without auxiliary modules or extra signaling.

	\item We construct a meta-learning-based fast-adaptation framework with online updating, in which image semantic transmission under different channel characteristics is formulated as distinct meta-learning tasks. Using only a few reference images, MAML is employed to obtain an optimal initialization that enables rapid adaptation to unseen channels with multi-dimensional characteristic variations, including average SNR, frequency selectivity, time selectivity, and path gain distributions.

	\item We design an adapter-based lightweight meta-learning strategy that freezes the backbone network and performs MAML and online fine-tuning exclusively on the adapters. This approach substantially reduces the computational overhead of online updates and the storage burden at the user terminal. We further design a receiver-only adapter update variant, which completely eliminates the trasmission overhead of encoder gradient feedback.

	\item Extensive simulations under diverse multipath channels with different power delay profiles (PDPs), delay spreads, and Doppler shifts demonstrate that the proposed Meta-IMSC scheme substantially enhances semantic recovery performance and achieves fast adaptation to varying channel conditions, while keeping the cost of each online update far below that of fine-tuning the entire model.
\end{itemize}

\subsection{Organization}
The rest of this paper is organized as follows. The system model is introduced and the problems are described in Section~\ref{sec:system}. In Section~\ref{sec:scheme}, we comprehensively present the proposed Meta-IMSC scheme. In Section~\ref{sec:simulations}, we provide extensive simulation results to evaluate the performance of the proposed scheme. Finally, Section~\ref{sec:conclusion} concludes the paper.

\section{System Model and Problem Description}\label{sec:system}
In this section, we first present the proposed implicit masking-enhanced OFDM semantic communication system. Then, we describe the time-varying multipath channel model and formulate the semantic communication optimization problems in dynamic wireless environments.

\subsection{System Model}

\begin{figure}[!t]
	\centering{\includegraphics[width=0.99\linewidth]{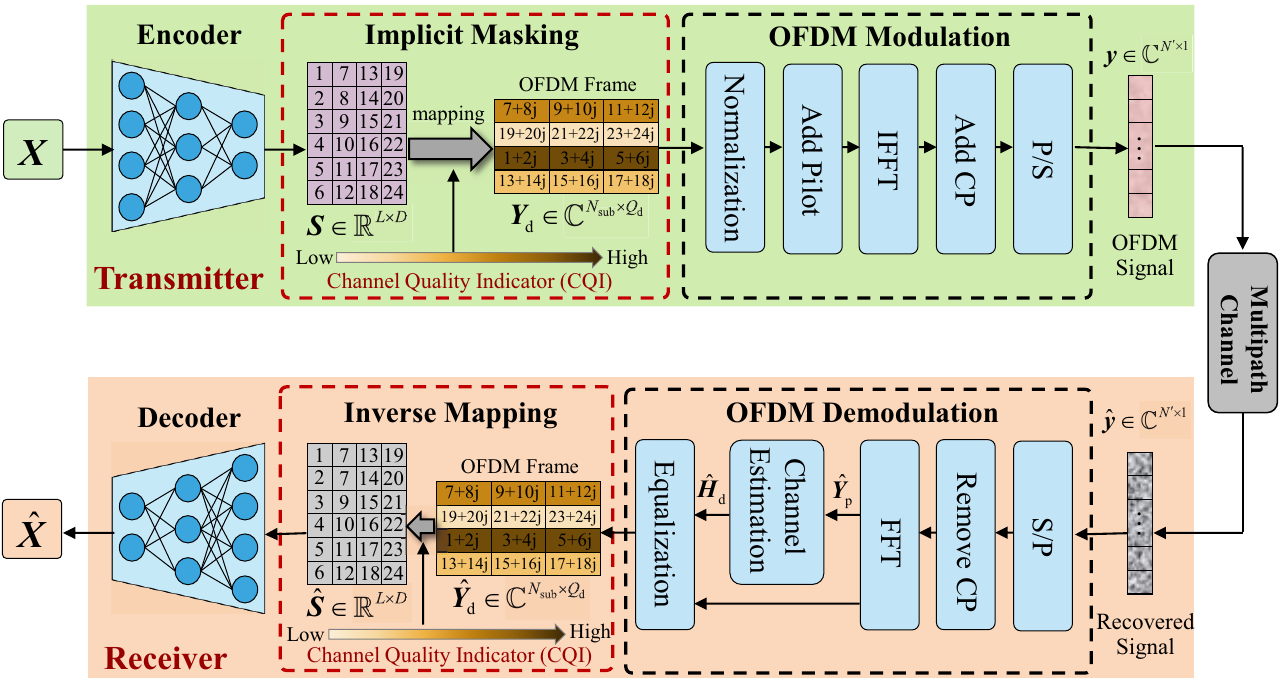}}
	\caption{System architecture of the Meta-IMSC scheme.}
	\label{fig:system}
\end{figure}

Consider a point-to-point OFDM semantic communication system for wireless image transmission, which consists of a transmitter, a wireless channel, and a receiver. At the transmitter, the encoded semantic feature symbols are mapped to OFDM subcarriers according to a designed mapping rule, and then transmitted over the wireless channel after OFDM modulation. At the receiver, the decoder recovers the image based on the semantic features obtained after OFDM demodulation and inverse subcarrier mapping, as illustrated in Fig.~\ref{fig:system}.

Given an input image $\boldsymbol{X} \in \mathbb{R}^{H \times W \times C}$, where $H$, $W$, and $C$ denote the height, width, and number of channels, respectively, the trainable neural network encoder $\mathcal{E}_{\boldsymbol{\phi}}$ encodes it into a semantic representation $\boldsymbol{S}$. Image-oriented encoders typically adopt convolutional~\cite{zhou2025feature, liu2024ofdm, wu2022channel} or Transformer~\cite{yang2023swinjscc, park2025importance, wu2024mambajscc} architectures to extract deep semantic information. Following this convention, this paper adopts SwinJSCC~\cite{yang2023swinjscc}, a Swin Transformer-based architecture, as the codec backbone. Under this architecture, the encoding process is expressed as
\begin{equation}
    \boldsymbol{S} = \mathcal{E}_{\boldsymbol{\phi}}(\boldsymbol{X}),
    \label{eq:encoding}
\end{equation}
where $\boldsymbol{S} \in \mathbb{R}^{L \times D}$ is the encoded semantic feature matrix, $L$ is the feature sequence length corresponding to the number of encoded semantic tokens, $D$ is the semantic feature dimension corresponding to the number of features per semantic token, and $\boldsymbol{\phi}$ denotes the learnable parameter set of the encoder.

The semantic feature matrix $\boldsymbol{S}$ is then converted into a frequency-domain OFDM frame $\boldsymbol{Y}_{\rm{d}} \in \mathbb{C}^{N_{\rm{sub}} \times Q_{\rm{d}}}$ through implicit masking and feature-to-subcarrier mapping operations, where $N_{\rm{sub}}$ is the number of OFDM subcarriers and $Q_{\rm{d}} = LD/(2N_{\rm{sub}})$ denotes the number of data OFDM symbols (assumed integer for simplicity). The feature-to-subcarrier mapping process relies solely on the relative ranking of subcarrier channel qualities as a channel quality indicator (CQI), without requiring precise channel state information (CSI). By this means, high-importance semantic features are mapped to high-quality subcarriers, as detailed in Section~\ref{sec:implicit}.

After subcarrier mapping, power normalization is applied to the frequency-domain OFDM symbol matrix $\boldsymbol{Y}_{\rm{d}}$ to satisfy the average transmit power constraint $P$. The normalized matrix $\tilde{\boldsymbol{Y}}_{\rm{d}}$ is given by
\begin{equation}
    \tilde{\boldsymbol{Y}}_{\rm{d}} = \sqrt{N_{\rm{sub}} Q_{\rm{d}} P} \frac{\boldsymbol{Y}_{\rm{d}}}{\|\boldsymbol{Y}_{\rm{d}}\|_{\rm{F}}},
\end{equation}
where $\| \cdot \|_{\rm F}$ denotes the Frobenius norm. Subsequently, $Q_{\rm{p}}$ block-type pilot symbols are inserted for channel estimation, forming the complete frequency-domain OFDM frame $\tilde{\boldsymbol{Y}} \in \mathbb{C}^{N_{\rm{sub}} \times Q}$ with $Q = Q_{\rm{d}} + Q_{\rm{p}}$. An $N_{\rm{sub}}$-point inverse fast Fourier transform (IFFT) is then applied to transform all frequency-domain OFDM symbols to the time domain:
\begin{equation}
    \boldsymbol{Y} = \mathbf{F}_{N_{\rm{sub}}}^{\rm{H}} \tilde{\boldsymbol{Y}},
\end{equation}
where $\boldsymbol{Y} \in \mathbb{C}^{N_{\rm{sub}} \times Q}$ is the time-domain OFDM symbol matrix and $\mathbf{F}_{N_{\rm{sub}}}$ is the $N_{\rm{sub}}$-point normalized discrete Fourier transform (DFT) matrix. To avoid inter-symbol interference, a cyclic prefix (CP) of length $N_{\rm{cp}}$ is prepended to each column of $\boldsymbol{Y}$. After parallel-to-serial (P/S) conversion, the resulting time-domain OFDM signal vector is $\boldsymbol{y} \in \mathbb{C}^{N' \times 1}$, where $N' = Q(N_{\rm{sub}} + N_{\rm{cp}})$. This paper quantifies the transmission overhead using the channel bandwidth ratio (CBR), defined as the ratio of transmitted complex semantic symbols to source image pixels. The CBR $R$ is given by
\begin{equation}
    R = \frac{N_{\rm{sub}} Q_{\rm{d}}}{H W C},
    \label{eq:cbr}
\end{equation}

After transmission over the time-varying multipath channel detailed in Section~\ref{sec:channel}, the $n$-th sample of the received time-domain signal vector $\hat{\boldsymbol{y}} \in \mathbb{C}^{N' \times 1}$ is given by
\begin{equation}
    \hat{y}[n] = \sum_{m=0}^{M-1} h[n, m] y[n-m] + w[n],  n = 0, 1, \dots, N'-1,
    \label{eq:rx_signal_td}
\end{equation}
where $\hat{y}[n]$ and $y[n]$ are the $n$-th elements of $\hat{\boldsymbol{y}}$ and $\boldsymbol{y}$, respectively, $h[n, m]$ denotes the $m$-th tap of the baseband equivalent discrete channel impulse response (CIR) at time instant $n$, $M$ is the number of discrete CIR taps, and $w[n] \sim \mathcal{CN}(0, \sigma_{\rm{n}}^2)$ is circularly symmetric complex AWGN with noise power $\sigma_{\rm{n}}^2$. The average signal-to-noise ratio (SNR) is defined as
\begin{equation}
    \bar{\gamma} = 10 \log_{10} \frac{P}{\sigma_{\rm{n}}^2} \quad \text{[dB]},
    \label{eq:snr_def}
\end{equation}
where the multipath channel is normalized to have unit average power gain, such that the average received signal power equals the transmit power $P$.

At the receiver, after serial-to-parallel (S/P) conversion and CP removal, the received time-domain OFDM symbol matrix $\hat{\boldsymbol{Y}} \in \mathbb{C}^{N_{\rm{sub}} \times Q}$ is formed. An $N_{\rm{sub}}$-point fast Fourier transform (FFT) is then applied to transform all time-domain OFDM symbols back to the frequency domain:
\begin{equation}
    \bar{\boldsymbol{Y}} = \mathbf{F}_{N_{\rm{sub}}} \hat{\boldsymbol{Y}},
\end{equation}
where $\bar{\boldsymbol{Y}} \in \mathbb{C}^{N_{\rm{sub}} \times Q}$ is the received frequency-domain OFDM symbol matrix. Let $\hat{\boldsymbol{Y}}_{\rm{p}} \in \mathbb{C}^{N_{\rm{sub}} \times Q_{\rm{p}}}$ denote the pilot symbols extracted from $\bar{\boldsymbol{Y}}$. The channel frequency response (CFR) at the data symbols, $\hat{\boldsymbol{H}}_{\rm{d}} \in \mathbb{C}^{N_{\rm{sub}} \times Q_{\rm{d}}}$, is obtained by least-squares (LS) estimation over the pilot positions followed by linear interpolation in the time domain. Minimum mean square error (MMSE) equalization with this estimate then yields the equalized data symbol matrix $\hat{\boldsymbol{Y}}_{\rm{d}} \in \mathbb{C}^{N_{\rm{sub}} \times Q_{\rm{d}}}$.

With the equalized data symbols, the received semantic feature matrix $\hat{\boldsymbol{S}} \in \mathbb{R}^{L \times D}$ is reconstructed by applying the inverse permutation to $\hat{\boldsymbol{Y}}_{\rm{d}}$ according to the known CQI and converting the symbols back to the real domain. Finally, the decoder reconstructs the output image as
\begin{equation}
    \hat{\boldsymbol{X}} = \mathcal{D}_{\boldsymbol{\theta}}(\hat{\boldsymbol{S}}),
    \label{eq:decoding}
\end{equation}
where $\boldsymbol{\theta}$ denotes the learnable parameter set of the decoder.

\subsection{Time-Varying Multipath Channel Model}\label{sec:channel}

\begin{figure}[!t]
	\centering\includegraphics[width=0.85\linewidth]{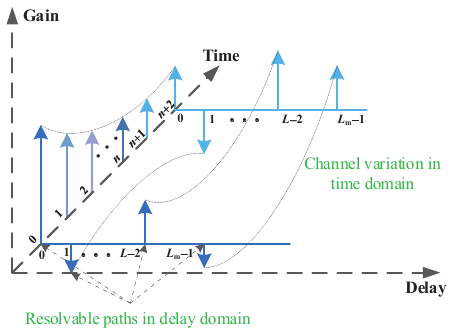}
	\caption{Illustration of the time-varying multipath channel.}
	\label{fig:channel}
\end{figure}

As illustrated in Fig.~\ref{fig:channel}, the time-varying multipath channel is characterized by the continuous-time CIR $h(t, \tau)$, which represents the channel gain at time $t$ for an impulse transmitted at time $t - \tau$:
\begin{equation}
	h(t, \tau) = \sum_{l=0}^{L_{\rm{m}}-1} h_l(t) \, \delta(\tau - \tau_l),
	\label{eq:cir}
\end{equation}
where $L_{\rm{m}}$ denotes the total number of resolvable paths, $h_l(t)$ is the complex path gain of the $l$-th path at time $t$, $\tau_l$ is the delay of the $l$-th path (assumed time-invariant over the considered time scale), and $\delta(\cdot)$ is the Dirac delta function. The total average channel power is normalized to unity, i.e., $\sum_{l=0}^{L_{\rm{m}}-1} P_l = 1$, where $P_l = \mathbb{E}[|h_l(t)|^2]$ is the average power of the $l$-th path. The root-mean-square (RMS) delay spread of the PDP, defined as $\sigma_\tau = \sqrt{\sum\nolimits_l P_l \tau_l^{2} - (\sum\nolimits_l P_l \tau_l)^{2}}$, characterizes the frequency selectivity of the channel.

The statistical properties of the path gains are described by Clarke's model, where each resolvable path is modeled as a wide-sense stationary (WSS) complex Gaussian random process. For a line-of-sight (LOS) path with Rician factor $\mathcal{K}_l > 0$, the path gain $h_l(t)$ is a non-zero-mean complex Gaussian process composed of a deterministic LOS component with power $\frac{\mathcal{K}_l}{\mathcal{K}_l+1}P_l$ and a zero-mean scattering component with power $\frac{1}{\mathcal{K}_l+1}P_l$, so that $h_l(t) \sim \mathcal{CN}\big(\sqrt{\frac{\mathcal{K}_l P_l}{\mathcal{K}_l+1}}, \frac{P_l}{\mathcal{K}_l+1}\big)$ and its envelope follows a Rician distribution. Setting $\mathcal{K}_l = 0$ yields the non-line-of-sight (NLOS) case, where $h_l(t) \sim \mathcal{CN}(0, P_l)$ with Rayleigh distributed envelope. The temporal correlation of the path gains follows $R_{h_l}(\tau) = P_l J_0(2\pi f_{\rm{m}} \tau)$, where $J_0(\cdot)$ is the zeroth-order Bessel function of the first kind and $f_{\rm{m}}$ is the maximum Doppler shift that determines the time selectivity of the channel.

Jakes' sum-of-sinusoids (SoS) method is adopted to generate the time-domain waveforms satisfying the above statistical properties. Each resolvable path is modeled as the superposition of $M_{\rm{ray}}$ complex sinusoids with different angles of arrival and initial phases:
\begin{multline}
	h_l(t) = \sqrt{\frac{\mathcal{K}_l P_l}{\mathcal{K}_l + 1}} \mathrm{e}^{\mathrm{j}(2\pi f_{\rm{m}} t \cos\alpha_{l,0} + \phi_{l,0})} \\
	+ \sqrt{\frac{P_l}{(\mathcal{K}_l + 1) M_{\rm{ray}}}} \sum_{m=1}^{M_{\rm{ray}}} \mathrm{e}^{\mathrm{j}(2\pi f_{\rm{m}} t \cos\alpha_{l,m} + \phi_{l,m})},
	\label{eq:jakes}
\end{multline}
where $\alpha_{l,m} \sim \mathcal{U}(0, 2\pi)$ and $\phi_{l,m} \sim \mathcal{U}(0, 2\pi)$ denote the angle of arrival and random initial phase of the $m$-th sub-ray of the $l$-th path, respectively. For NLOS paths ($\mathcal{K}_l = 0$), the LOS component vanishes and \eqref{eq:jakes} reduces to the standard Rayleigh fading simulator. As $M_{\rm{ray}} \to \infty$, the central limit theorem ensures that the synthesized waveform converges to the complex Gaussian process described by Clarke's model.

To obtain a discrete-time representation suitable for baseband processing, the continuous-time CIR is sampled with sampling interval $T_s$. The resulting baseband equivalent discrete CIR captures the combined effect of the physical multipath channel and the transceiver filtering. Assuming ideal Nyquist low-pass filters at both the transmitter and receiver, the discrete CIR at the $n$-th sampling instant is obtained via sinc interpolation as
\begin{equation}
	h[n, m] = \sum_{l=0}^{L_{\rm{m}}-1} h_l(n T_s) \operatorname{sinc}\!\left(m - \frac{\tau_l}{T_s}\right),
	\label{eq:disc_cir}
\end{equation}
where $m = 0, 1, \dots, M-1$, and $M = \lceil \tau_{L_{\rm{m}}-1} / T_s \rceil$, and $\tau_{L_{\rm{m}}-1}$ is the maximum excess delay.

In summary, the small-scale fading behavior of the time-varying multipath channel is governed by three parameter groups: the PDP $\{P_l, \tau_l\}_{l=0}^{L_{\rm{m}}-1}$, which determines the frequency selectivity; the maximum Doppler shift $f_{\rm{m}}$, which determines the time selectivity; and the per-path Rician factors $\{\mathcal{K}_l\}_{l=0}^{L_{\rm{m}}-1}$, which characterize the path gain distribution and also affect the depth of the frequency-selective fading. Together with the average received SNR $\bar{\gamma}$ representing large-scale fading, the overall channel characteristic can be compactly parameterized by the set
\begin{equation}
	\Theta = \big\{ \bar{\gamma}, \; \{P_l, \tau_l, \mathcal{K}_l\}_{l=0}^{L_{\rm{m}}-1}, \; f_{\rm{m}} \big\}.
	\label{eq:Theta}
\end{equation}

\subsection{Problem Description}\label{sec:problem}

In the considered OFDM semantic communication system operating over dynamic wireless channels, two fundamental challenges must be addressed to achieve robust, high-fidelity, and efficient image transmission.

The first is \textit{zero-overhead semantic importance awareness}. Matching high-importance semantic features to high-quality subcarriers significantly improves reconstruction fidelity. Obtaining this gain requires knowing which features are important, yet the black-box nature of DNN-based semantic encoders makes their features neither interpretable nor naturally ordered. With no direct means of assessing feature importance, conventional schemes resort to an explicit importance estimator, which incurs the extra computation and the signaling overhead for conveying importance ordering. Achieving accurate importance awareness without these overheads remains a nontrivial problem.

\begin{figure}[!t]
	\centering\includegraphics[width=0.75\linewidth]{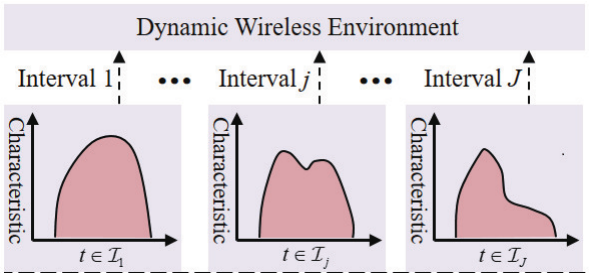}
	\caption{Illustration of the dynamic wireless environment.}
	\label{fig:dynamic_env}
\end{figure}

The second is \textit{fast adaptation to multi-dimensional channel variations}. In practical dynamic environments, the multi-dimensional channel characteristics captured in~\eqref{eq:Theta} can change significantly over time as the user moves and the propagation environment evolves. As illustrated in Fig.~\ref{fig:dynamic_env}, the transmission timeline is divided into intervals, where the channel characteristic $\Theta$ remains approximately constant within each interval but may vary considerably across intervals. A model trained under one channel characteristic suffers performance degradation when deployed under another, and the degradation grows more severe as more dimensions of $\Theta$ vary at once. The natural solution is to perform a targeted online update using a small amount of data collected from the current channel. However, online adaptation inevitably incurs additional communication overhead for transmitting training samples and feeding back gradients from the receiver to the transmitter, as well as computational overhead for gradient calculation and parameter updates. To minimize resource consumption, the adaptation must be fast, requiring only a limited number of training samples and gradient update steps. Formally, for the $m$-th transmission interval with channel characteristic $\Theta_m$, the problem is to find the optimal model parameters under these stringent constraints:
\begin{equation}
	\begin{aligned}
		\boldsymbol{\psi}_m^* = \arg\min_{\boldsymbol{\psi}} \; &\mathbb{E}_{\boldsymbol{X}} \, \mathbb{E}_{\boldsymbol{h} \sim p(\boldsymbol{h}|\Theta_m)} \big[ \ell(\boldsymbol{X}, \hat{\boldsymbol{X}}(\boldsymbol{\psi}, \boldsymbol{h})) \big] \\
		\text{s.t.} \quad &|\mathcal{S}| \leq K_{\max}, \\
		&N_{\rm{step}} \leq T_{\max},
	\end{aligned}
	\label{eq:prob2}
\end{equation}
where $\boldsymbol{\psi}$ denotes the set of model parameters to be updated online, $\mathcal{S}$ is the set of available training samples from the current channel with $K_{\max}$ being the maximum number of samples, and $N_{\rm{step}}$ is the number of gradient update steps with $T_{\max}$ being the maximum number of steps. Here, $\ell(\cdot, \cdot)$ denotes the per-image reconstruction loss, instantiated as the mean squared error (MSE) between the source and reconstructed images. The key challenge lies in achieving near-optimal adaptation performance under the extremely limited sample and computation budget, which demands both a favorable parameter initialization and a highly efficient update strategy.

Addressing these two challenges calls for a design that achieves zero-overhead importance awareness, and enables fast online adaptation to multi-dimensional channel variations. The proposed Meta-IMSC scheme, detailed in the following section, is built on precisely these two design principles.

\section{The Proposed Meta-IMSC Scheme}\label{sec:scheme}
This section elaborates the proposed Meta-IMSC scheme, which consists of three parts: the implicit masking-based importance awareness scheme, the MAML-based fast adaptation framework with online updates, and the lightweight adapter design together with its two-stage training strategy.

\subsection{Implicit Masking-based Importance Awareness}\label{sec:implicit}
\begin{figure}[!t]
	\centering\includegraphics[width=0.89\linewidth]{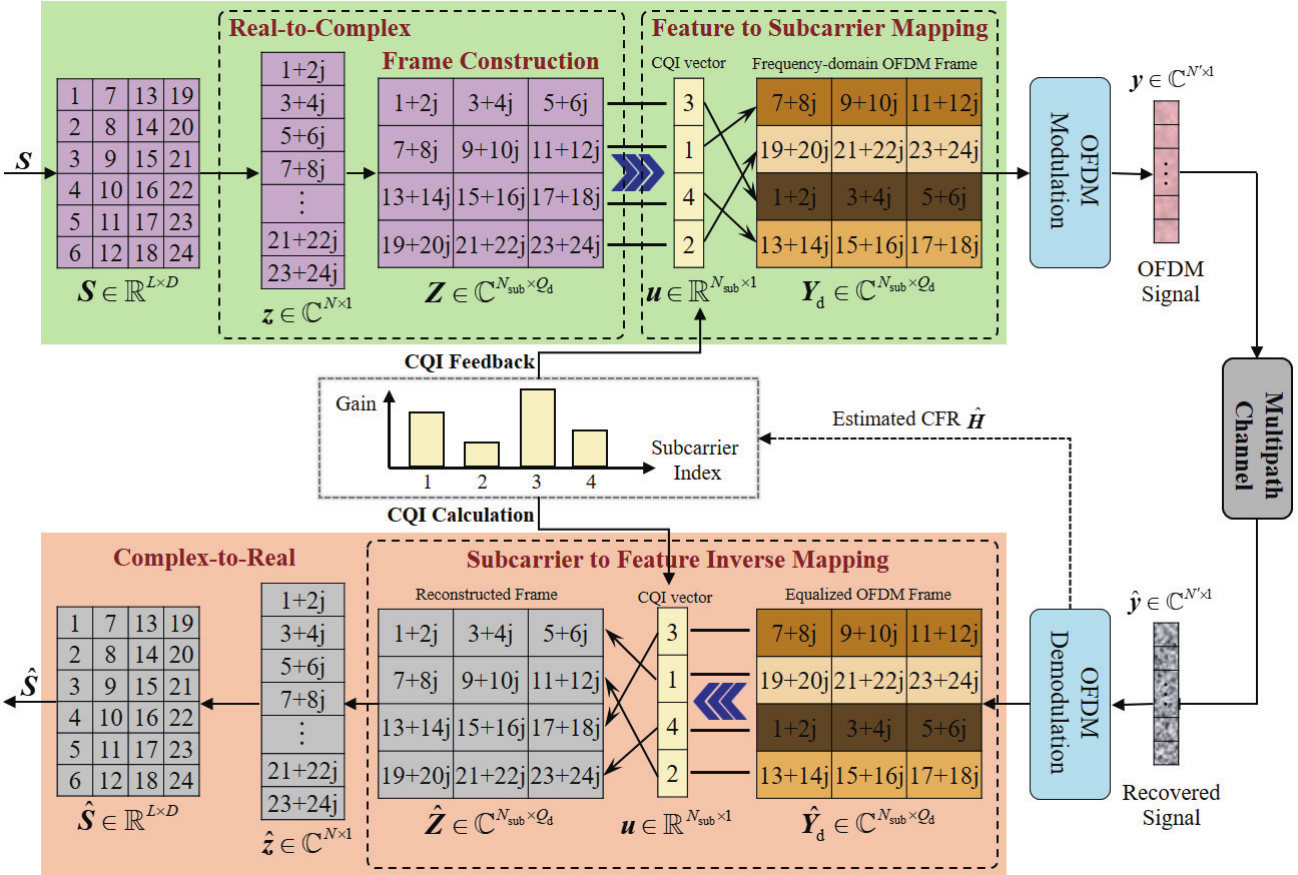}
	\caption{The implicit masking and subcarrier mapping scheme.}
	\label{fig:conversion}
\end{figure}

The zero-overhead requirement precludes a dedicated module for estimating importance, so importance is never computed explicitly and instead emerges from the transmission process itself. The proposed scheme achieves this by assigning feature channels to subcarriers of differing quality, so that the subcarrier mapping itself acts as an implicit masking operation, imposing on each feature channel a ``masking probability'' that reflects the quality of its assigned subcarriers. Fig.~\ref{fig:conversion} illustrates the mechanism, and the following subsections detail it.

\subsubsection{Real-to-Complex Conversion and Frame Construction}
To enable importance differentiation at the feature level, the semantic feature matrix $\boldsymbol{S} \in \mathbb{R}^{L \times D}$ produced by the encoder is flattened in column-major order and adjacent pairs of real elements are combined into complex symbols, forming a complex vector $\boldsymbol{z} \in \mathbb{C}^{LD/2 \times 1}$. Specifically, for each column $d = 1, 2, \dots, D$ of $\boldsymbol{S}$, the $L$ real elements are paired sequentially into $L/2$ complex symbols:
\begin{equation}
	\boldsymbol{z}\big[(d-1)L/2 + l\big] = S[2l-1, d] + {\rm{j}}\,S[2l, d],
	\label{eq:col_major}
\end{equation}
where $l = 1, 2, \dots, L/2$ indexes the within-column complex symbol and $d$ indexes the feature channel.

For OFDM transmission, the complex vector $\boldsymbol{z}$ is then reshaped in row-major order into the OFDM frame form
\begin{equation}
	\boldsymbol{Z} = \operatorname{reshape}(\boldsymbol{z}) \in \mathbb{C}^{N_{\rm{sub}} \times Q_{\rm{d}}}.
	\label{eq:ztilde}
\end{equation}
As a result, elements from the same column of $\boldsymbol{S}$, i.e., the same feature channel, are aggregated into adjacent positions of $\boldsymbol{Z}$, and features from earlier columns are placed in foreground rows of $\boldsymbol{Z}$. Consequently, the subsequent subcarrier mapping will operate at the feature-channel granularity. Alternatively, the elements of $\boldsymbol{S}$ can be flattened in row-major order, which yields \textit{token-level} implicit masking, where the encoder learns to identify important spatial regions. Column-major flattening is adopted as the default here because the number of feature channels, unlike the number of tokens, does not depend on the input image resolution.

\subsubsection{Feature-to-Subcarrier Mapping}\label{sec:learning}
Let $\hat{\boldsymbol{H}} \in \mathbb{C}^{N_{\rm{sub}} \times Q}$ denote the estimated CFR at the receiver for the current image transmission interval. To implement the CQI-based feature-to-subcarrier mapping, the relative ordering of subcarrier channel gains is required. Assuming this ordering remains stable over $Q$ OFDM symbol durations, the CFR at a single OFDM symbol suffices as a representative snapshot for extracting the ordering information. Let $\tilde{q} \in \{1, 2, \dots, Q\}$ index this symbol; without loss of generality, we set $\tilde{q}=1$ throughout this work. The receiver computes the per-subcarrier channel gains $|\hat{\boldsymbol{H}}_{\tilde{q}}|$ from the $\tilde{q}$-th column of $\hat{\boldsymbol{H}}$ and sorts them in descending order, yielding the CQI vector
\begin{equation}
	\boldsymbol{u} = \operatorname{argsort}(|\hat{\boldsymbol{H}}_{\tilde{q}}|, \text{descending}),
	\label{eq:csi_rank}
\end{equation}
where $\boldsymbol{u}[1]$ indexes the subcarrier with the highest channel gain and $\boldsymbol{u}[N_{\rm{sub}}]$ indexes that with the lowest. A CQI report at the transmitter is a prerequisite of any importance-aware subcarrier mapping, since without it even a perfect importance ordering cannot be matched to the subcarrier qualities; it is therefore a common cost of all such schemes, not an overhead introduced by the proposed one. Moreover, because the mapping depends on the relative ordering of the subcarrier gains alone, the report requires only $N_{\rm{sub}}\lceil \log_2 N_{\rm{sub}} \rceil$ bits per transmission interval. 

With the CQI vector $\boldsymbol{u}$, the rows of $\boldsymbol{Z}$ are mapped to subcarriers according to
\begin{equation}
	\boldsymbol{Y}_{\rm{d}}[\boldsymbol{u}[i], :] = \boldsymbol{Z}[i, :], \quad i = 1, 2, \dots, N_{\rm{sub}}.
	\label{eq:perm}
\end{equation}
This mapping assigns the foreground rows of $\boldsymbol{Z}$ to the highest-quality subcarriers and the background rows to the lowest-quality ones, so that the position of a row acts as an implicit masking probability. Crucially, this ``masking'' is not realized by discarding symbols, but is manifested through the differential channel qualities of the subcarriers to which each row is assigned.

Because column-major flattening groups the rows of $\boldsymbol{Z}$ by feature channel, the masking operates at the \textit{channel level}: over sufficiently many training iterations, the feature channels placed in foreground rows are protected by higher-quality subcarriers and therefore contribute less to the reconstruction error, whereas those in background rows contribute more. The end-to-end reconstruction loss therefore drives the encoder to concentrate critical semantic information in foreground channels and to relegate less critical content to background channels, so that the channel-wise importance ordering is an emergent behavior of end-to-end training.

\subsubsection{Inverse Mapping and Complex-to-Real Conversion}
At the receiver, after OFDM demodulation, the equalized data OFDM frame $\hat{\boldsymbol{Y}}_{\rm{d}} \in \mathbb{C}^{N_{\rm{sub}} \times Q_{\rm{d}}}$ is obtained. Since the transmitter applied a CQI-based feature-to-subcarrier mapping, the receiver must invert this mapping using the same CQI vector $\boldsymbol{u}$ to restore the original row ordering:
\begin{equation}
    \hat{\boldsymbol{Z}}[\boldsymbol{u}[i], :] = \hat{\boldsymbol{Y}}_{\rm{d}}[i, :], \quad i = 1, 2, \dots, N_{\rm{sub}},
    \label{eq:inv_perm}
\end{equation}
where $\hat{\boldsymbol{Z}} \in \mathbb{C}^{N_{\rm{sub}} \times Q_{\rm{d}}}$ denotes the recovered pre-permutation matrix. Subsequently, the complex symbols are converted back to real values. The matrix $\hat{\boldsymbol{Z}}$ is flattened into a complex vector, and each complex element is decomposed into its real and imaginary parts. The resulting real-valued sequence is rearranged by reversing the column-major conversion to recover the semantic feature matrix $\hat{\boldsymbol{S}} \in \mathbb{R}^{L \times D}$, which is then fed to the decoder for image reconstruction.

\subsection{MAML-based Fast Online Adaptation Framework}\label{sec:maml}
Section~\ref{sec:problem} established that the model must adapt to a new channel within a stringent sample and computation budget, which is exactly the regime that meta-learning is designed for. We therefore adopt MAML~\cite{finn2017maml} and restrict the meta-learned parameters to a small subset of the model, detailed in Section~\ref{sec:adapter}. The following subsections define the meta-learning task, describe the meta-training procedure, and present the online adaptation strategy.

\subsubsection{Meta-Learning Task Definition}
In the MAML framework, the basic unit of training is a \textit{task} rather than an individual sample. In the OFDM semantic communication context considered here, a meta-learning task $\mathcal{T}_i$ is defined as end-to-end image semantic transmission under a specific channel characteristic $\Theta_i$:
\begin{equation}
	\mathcal{T}_i = (\Theta_i, \mathcal{S}_i, \mathcal{Q}_i),
	\label{eq:task}
\end{equation}
where each task comprises a support set $\mathcal{S}_i = \{\boldsymbol{X}_r\}_{r=1}^K$ and a query set $\mathcal{Q}_i = \{\boldsymbol{X}_t\}_{t=1}^{Q_{\rm q}}$. Both sets are sampled under the same channel characteristic $\Theta_i$, but each sample experiences an independent instantaneous channel realization. The support set contains $K$ reference images known to both the transmitter and receiver, representing the few samples available for online fine-tuning upon each change in channel conditions. The query set contains $Q_{\rm q}$ independent images for evaluating the generalization performance of the adapted model under this channel characteristic. The support-query partition is essential: adaptation is performed on the support set and evaluated on the query set, so the initialization is optimized for adaptability rather than for fitting a single channel.

The meta-training task distribution is
\begin{equation}
	p(\mathcal{T}) = p(\Theta) \cdot p(\boldsymbol{X}),
	\label{eq:task_dist}
\end{equation}
where $p(\Theta)$ spans the channel parameter distribution across all target deployment scenarios; the construction of this pool is described in Section~\ref{sec:simulations}. Sampling from this distribution yields diverse channel tasks.

\subsubsection{Meta-Training Process}
\begin{figure}[!t]
	\centering
	\includegraphics[width=0.99\linewidth]{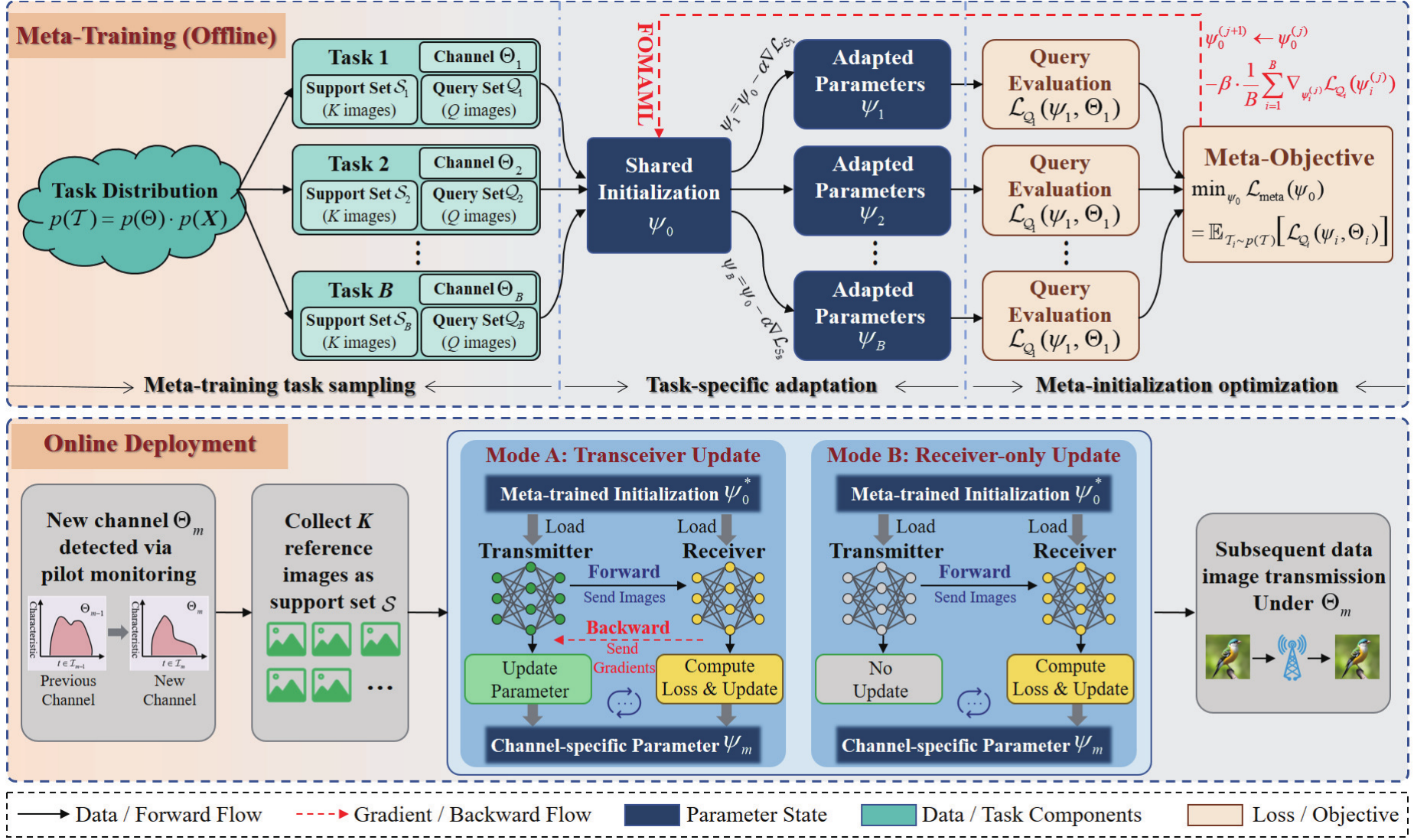}
	\caption{Illustration of the MAML-based offline learning and online update framework for fast channel adaptation.}
	\label{fig:maml}
\end{figure}

In the proposed MAML framework, meta-training proceeds through two alternating phases: task-specific adaptation and meta-initialization optimization, as illustrated in Fig.~\ref{fig:maml}. Let $\boldsymbol{\psi}_0$ denote the shared parameter initialization from which adaptation begins for each task, whose composition is specified in Section~\ref{sec:adapter}. Meta-training iterates over many rounds; the following describes the $j$-th round.

\textit{Task-specific adaptation (inner loop):} This phase simulates online fine-tuning under a new channel condition. For each task $\mathcal{T}_i$ sampled from $p(\mathcal{T})$, starting from the current initialization $\boldsymbol{\psi}_0^{(j)}$, a single gradient descent step (or a few steps) is taken on the support set to obtain task-adapted parameters:
\begin{equation}
	\boldsymbol{\psi}_i^{(j)} = \boldsymbol{\psi}_0^{(j)} - \alpha \nabla_{\boldsymbol{\psi}_0^{(j)}} \mathcal{L}_{\mathcal{S}_i}(\boldsymbol{\psi}_0^{(j)}, \Theta_i),
	\label{eq:inner}
\end{equation}
where $\alpha$ is the inner-loop learning rate and $\mathcal{L}_{\mathcal{S}_i}$ denotes the average reconstruction loss over the support set $\mathcal{S}_i$, computed by averaging the per-image loss $\ell(\cdot, \cdot)$ over its $K$ samples. This step moves the parameters from the shared initialization toward a configuration better suited to the current channel task.

\textit{Meta-initialization optimization (outer loop):} This phase evaluates the quality of the adapted parameters and refines the shared initialization accordingly. The meta-objective over the entire training process is to minimize the expected query-set loss across all tasks:
\begin{equation}
	\min_{\boldsymbol{\psi}_0} \; \mathcal{L}_{\text{meta}}(\boldsymbol{\psi}_0) = \mathbb{E}_{\mathcal{T}_i \sim p(\mathcal{T})} \big[ \mathcal{L}_{\mathcal{Q}_i}(\boldsymbol{\psi}_i, \Theta_i) \big],
	\label{eq:meta_obj}
\end{equation}
where $\boldsymbol{\psi}_i$ denotes the task-adapted parameters obtained from $\boldsymbol{\psi}_0$ through the inner loop and $\mathcal{L}_{\mathcal{Q}_i}$ is their average reconstruction loss over the query set $\mathcal{Q}_i$. This objective is optimized through iterative gradient descent; in the $j$-th round, the initialization is updated as
\begin{equation}
	\boldsymbol{\psi}_0^{(j+1)} \leftarrow \boldsymbol{\psi}_0^{(j)} - \beta \nabla_{\boldsymbol{\psi}_0^{(j)}} \mathcal{L}_{\text{meta}}(\boldsymbol{\psi}_0^{(j)}),
	\label{eq:outer}
\end{equation}
with $\beta$ denoting the outer-loop (meta) learning rate.

Computing $\nabla_{\boldsymbol{\psi}_0^{(j)}} \mathcal{L}_{\text{meta}}$ exactly requires differentiating through the inner-loop update, which involves second-order derivatives and incurs substantial computational cost. To keep the training cost manageable, we adopt first-order MAML (FOMAML), which neglects the second-order terms and approximates the meta-gradient as
\begin{equation}
	\nabla_{\boldsymbol{\psi}_0^{(j)}} \mathcal{L}_{\text{meta}}(\boldsymbol{\psi}_0^{(j)}) \approx \mathbb{E}_{\mathcal{T}_i}\big[ \nabla_{\boldsymbol{\psi}_i^{(j)}} \mathcal{L}_{\mathcal{Q}_i}(\boldsymbol{\psi}_i^{(j)}, \Theta_i) \big].
	\label{eq:fomaml}
\end{equation}
In effect, the meta-update is performed directly using the average query-set gradient of the adapted parameters from each task. Algorithm~\ref{alg:metatrain} summarizes the complete meta-training procedure.

\begin{algorithm}[tb]
	\caption{MAML-based Meta-Training for Meta-IMSC}
	\label{alg:metatrain}
	\begin{algorithmic}[1]
		\REQUIRE Meta-training channel set $\mathcal{C}_{\rm{train}}$; image dataset $\mathcal{D}$; support set size $K$; query set size $Q_{\rm q}$; meta-batch size $B$; inner-loop learning rate $\alpha$; outer-loop learning rate $\beta$; inner-loop update steps $T$.
		\STATE Initialize trainable parameters $\boldsymbol{\psi}_0$ (backbone frozen).
		\WHILE{not converged}
			\STATE Sample $B$ channel characteristics $\{\Theta_i\}_{i=1}^B$ from $\mathcal{C}_{\rm{train}}$
			\FOR{each $\Theta_i$}
				\STATE Sample $K+Q_{\rm q}$ images from $\mathcal{D}$, split into $\mathcal{S}_i$, $\mathcal{Q}_i$
				\STATE \textbf{Inner loop:} $\boldsymbol{\psi}_i \leftarrow \boldsymbol{\psi}_0$.
				\FOR{$t = 1$ to $T$}
					\STATE Simulate OFDM transmission with channel $\Theta_i$ for samples in $\mathcal{S}_i$.
					\STATE Compute $\mathcal{L}_{\mathcal{S}_i}(\boldsymbol{\psi}_i, \Theta_i)$.
					\STATE $\boldsymbol{\psi}_i \leftarrow \boldsymbol{\psi}_i - \alpha \nabla_{\boldsymbol{\psi}_i} \mathcal{L}_{\mathcal{S}_i}$.
				\ENDFOR
				\STATE Simulate OFDM transmission with channel $\Theta_i$ for samples in $\mathcal{Q}_i$.
				\STATE Compute $\mathcal{L}_{\mathcal{Q}_i}(\boldsymbol{\psi}_i, \Theta_i)$.
			\ENDFOR
			\STATE \textbf{Outer loop:} $\boldsymbol{\psi}_0 \leftarrow \boldsymbol{\psi}_0 - \beta \frac{1}{B} \sum_{i=1}^B \nabla_{\boldsymbol{\psi}_i} \mathcal{L}_{\mathcal{Q}_i}$.
		\ENDWHILE
		\ENSURE Meta-trained initialization $\boldsymbol{\psi}_0^*$.
	\end{algorithmic}
\end{algorithm}

\subsubsection{Online Inference and Fast Adaptation}
After meta-training converges, we obtain the meta-trained initialization $\boldsymbol{\psi}_0^*$. This initialization is well positioned with respect to a wide range of channel tasks, so that only a few samples and very few gradient steps are needed to reach a favorable parameter configuration for any new channel. During online deployment, the receiver estimates the current channel statistics via pilot signals and compares them with those of the previous interval using a similarity metric. When the dissimilarity exceeds a preset threshold, a significant channel change is declared and an online update is triggered. The system then collects $K$ known reference images to form the support set $\mathcal{S}_m$ and, starting from $\boldsymbol{\psi}_0^*$, performs a few gradient steps on $\mathcal{S}_m$ to obtain the channel-specific parameters $\boldsymbol{\psi}_m$, which are used for the subsequent data image transmission during this interval. No outer-loop update is performed during online inference.

Depending on whether the transmitter-side parameters participate in the update, two online update modes are available. In \textit{Mode A} (transceiver update), the parameters at both the transmitter and the receiver are jointly updated, and the gradient information required to update the transmitter-side parameters is fed back to the transmitter. In \textit{Mode B} (receiver-only update), only the receiver-side parameters are updated, which completely eliminates the gradient-feedback overhead. Either mode requires only $K$ reference images and a very small number of gradient steps, making the online adaptation feasible for real-time deployment.

\subsection{Lightweight Adapter Design and Training Strategy}\label{sec:adapter}
Section~\ref{sec:maml} established the MAML-based meta-learning framework, in which the composition of the meta-learned initialization $\boldsymbol{\psi}_0$ was left unspecified. A natural choice is to treat the entire codec as $\boldsymbol{\psi}_0$; however, this is impractical for resource-constrained terminals, as it requires updating and storing ten of millions of parameters at every online adaptation. We therefore adopt a frozen-backbone plus lightweight-adapter strategy: the Swin backbone is pre-trained offline and then frozen, while only the lightweight adapter parameters inserted into the backbone are meta-learned. The meta-learned parameter set $\boldsymbol{\psi}_0$ thus consists exclusively of these adapter parameters, so that the backbone's general semantic expression capability is preserved while the computation and memory overhead of online adaptation is substantially reduced.

\subsubsection{Model Architecture}

\begin{figure}[!t]
	\centering\includegraphics[width=0.70\linewidth]{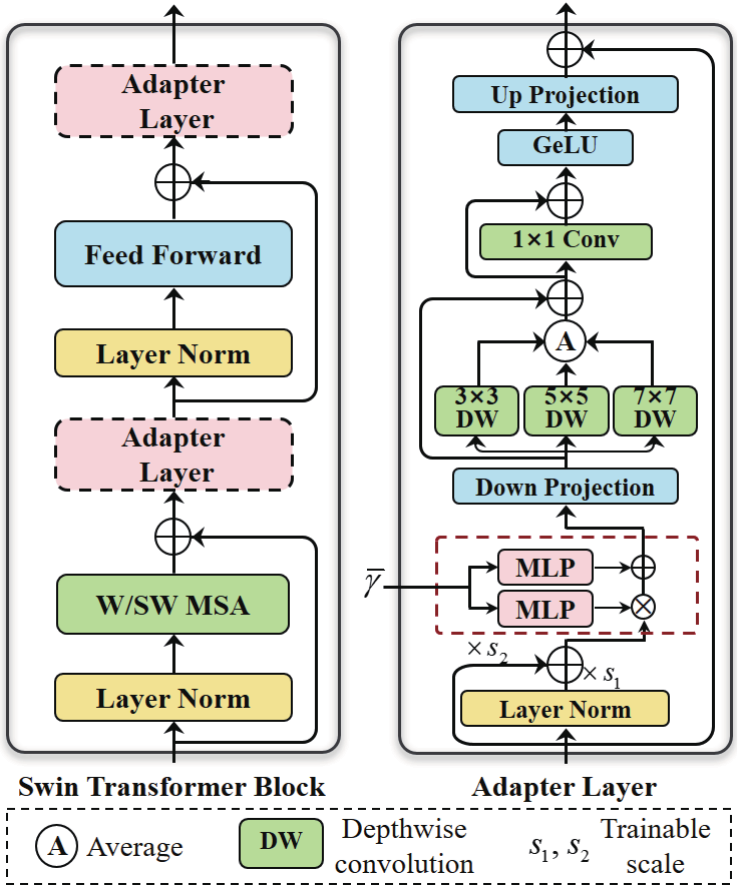}
	\caption{Architecture of the Swin Transformer codec with lightweight adapter insertion \cite{yin2024mona}.}
	\label{fig:adapter}
\end{figure}

Following the design of SwinJSCC~\cite{yang2023swinjscc}, we adopt the Swin Transformer as the backbone network of the codec. The lightweight adapter is designed based on MONA (Multi-cognitive Adapter)~\cite{yin2024mona}, whose insertion position and structure are illustrated in Fig.~\ref{fig:adapter}. MONA is a plug-and-play adapter specifically tailored to the Swin Transformer. Its core component is a multi-cognitive filtering module, which combines parallel depth-wise convolutions with different kernel sizes through mean fusion, together with an input normalization optimization layer, so as to capture feature distribution variations from multiple receptive field scales. We further equip the adapter with a feature-wise linear modulation module, which maps the average SNR $\bar{\gamma}$ to per-channel scaling and shifting coefficients, enabling the adapter to recalibrate semantic features in response to channel distortion.

\subsubsection{Training Strategy}

The proposed model is trained in two stages: joint pre-training and meta-training.

\textit{Stage 1 (Joint pre-training):} The Swin backbone and the lightweight adapters are jointly trained end-to-end on a multi-channel-characteristic dataset using standard optimization (non-meta-learning). This stage establishes the backbone's general image semantic expression capability while endowing the adapters with baseline multi-channel adaptability. For channel sampling, one small-scale channel realization, comprising the PDP, $\sigma_\tau$, and $f_{\rm{m}}$, is drawn per mini-batch, whereas the average SNR $\bar{\gamma}$ is drawn independently for each sample, so that the model is exposed to a wide range of channel conditions within every batch. After pre-training, the parameters of the Swin backbone and linear mapping layers are fixed and will not participate in subsequent training.

\textit{Stage 2 (Meta-training):} With the Swin backbone frozen, MAML meta-training (Algorithm~\ref{alg:metatrain}) updates only the adapter parameters. The meta-training channel set covers diverse channel characteristics, and the output is the optimal adapter initialization $\boldsymbol{\psi}_0^*$, from which the adapters rapidly converge to channel-specific parameters with very few samples and gradient steps on unseen channels. This stage accommodates both online update modes described in Section~\ref{sec:maml}: for Mode A, all adapters are meta-trained, whereas for Mode B, meta-training is restricted to the receiver-side adapters, and the pre-trained backbone together with the transmitter-side adapters remains frozen.

\section{Simulations and Performance Analysis}\label{sec:simulations}
This section presents simulation results evaluating the proposed Meta-IMSC scheme, covering the semantic recovery performance of the implicit masking mechanism and the fast channel adaptation capability of the adapter-based meta-learning and online update framework.

\subsection{Simulation Settings}

\subsubsection{Dataset}
We evaluate the proposed scheme on both low-resolution and high-resolution images. For low resolution, the CIFAR-10 dataset~\cite{krizhevsky2009cifar} is adopted, comprising 50,000 training images and 10,000 test images of size $32 \times 32 \times 3$. For high resolution, DIV2K~\cite{agustsson2017ntire} provides the training set, where five random $256 \times 256$ crops are drawn from each of its 800 images per epoch, augmenting the training set to 4,000 samples. The Kodak dataset~\cite{kodak1999suite} serves as the test set, consisting of 24 images of spatial resolution $512 \times 768$. All images are normalized to the range $[0, 1]$.

\subsubsection{Model and Training Configuration}
The codec backbone adopts the SwinJSCC architecture and follows its default configurations~\cite{yang2023swinjscc}, with the depth adapted to the image resolution: the encoder and decoder each use two Swin Transformer stages with a window size of 2 for low-resolution images and four stages with a window size of 8 for high-resolution images. A lightweight adapter is inserted at a fixed position within each Swin Transformer block, its input feature dimension equaling that of the block at which it is inserted, and the bottleneck dimension between the down-projection and the up-projection is fixed to 64.

Consistent with the two-stage strategy described in Section~\ref{sec:adapter}, the model is pre-trained first and then meta-trained. In the pre-training stage, the Adam optimizer and the per-pixel MSE loss are adopted with a learning rate of $1\times10^{-4}$ over 400 epochs, and the checkpoint attaining the lowest validation loss is retained. The batch size is set to 256 for CIFAR-10 and 16 for DIV2K, and the average SNR experienced by each sample is drawn uniformly from $[0, 30]$~dB. In the meta-training stage, the outer-loop and inner-loop learning rates are set to $\beta = 1\times10^{-4}$ and $\alpha = 0.01$. Each iteration processes 8 tasks, with a support set of $K = 16$ images and a query set of $Q_{\rm q} = 48$ images, over 8,000 iterations. Unless otherwise specified, the CBR is set to $1/6$ for CIFAR-10 and $1/24$ for the high-resolution DIV2K and Kodak images, and all implementations are carried out in PyTorch on a single NVIDIA Tesla V100 GPU.

\subsubsection{OFDM System Parameters}
Two OFDM configurations are adopted for the low- and high-resolution images, respectively. For CIFAR-10, the system operates with $N_{\rm{sub}}=64$ subcarriers and a cyclic prefix of $N_{\rm{cp}}=16$ samples at a sampling rate of 1~MHz, whereas for DIV2K and Kodak it operates with $N_{\rm{sub}}=1024$ subcarriers and $N_{\rm{cp}}=256$ samples at 10~MHz. Both configurations insert $Q_{\rm{p}}=4$ block-type pilot symbols, with channel estimation and equalization performed as described in Section~\ref{sec:system}.

\subsubsection{Channel Configurations}
Three TDL channel models defined in 3GPP TR 38.901~\cite{3gpp38901} are adopted to span different degrees of frequency selectivity: TDL-A with all NLoS paths and the strongest frequency selectivity, TDL-D with a first-tap Rician factor of $\mathcal{K}_0=5$~dB, and TDL-E with a first-tap Rician factor of $\mathcal{K}_0=10$~dB and the weakest frequency selectivity. For a given PDP, a larger $\sigma_\tau$ yields stronger frequency selectivity, so $\sigma_\tau$ is treated as a controllable dimension and varied across the experiments.

\textit{Meta-learning channel pool:} During meta-training, channel characteristics $\Theta_i$ are sampled as follows: $\bar{\gamma} \sim \mathcal{U}(0, 30)$~dB, the PDP type is drawn uniformly from the TDL-A, TDL-D, and TDL-E templates, $\sigma_\tau$ from $\{100, 200, 500, 1000\}$~ns, and $f_{\rm{m}}$ from $\{20, 200, 400, 600, 800\}$~Hz.

\subsubsection{Baselines}\label{sec:baselines}
The baselines fall into two groups. All of them adopt SwinJSCC~\cite{yang2023swinjscc} as the backbone network.

\textit{Implicit masking study:} These baselines are trained under a fixed small-scale channel with random SNR and tested under the matched channel, so that the gain of implicit masking is isolated from channel variation.

\begin{itemize}
	\item \textbf{SwinJSCC}~\cite{yang2023swinjscc}: A deep JSCC scheme without importance awareness and subcarrier mapping.

	\item \textbf{AttenImp}~\cite{yang2023swinjscc,park2025importance}: An explicit importance-aware scheme following~\cite{park2025importance}, which estimates feature importance with an attention module and maps subcarriers accordingly; the Channel ModNet of~\cite{yang2023swinjscc} serves as that module.

	\item \textbf{GradImp}~\cite{liu2024ofdm}: A gradient-based explicit importance-aware scheme that quantifies feature importance by the gradient magnitude with respect to the MSE loss on the trained model and maps subcarriers accordingly.

	\item \textbf{BPG-LDPC}: A separation-based scheme combining Better Portable Graphics (BPG) compression with low-density parity-check (LDPC) channel coding and quadrature amplitude modulation (QAM). Its LDPC decoder adopts min-sum decoding with 20 iterations and a block length of 1944, and the BPG quality factor, the QAM order, and the LDPC code rate are adjusted so that the achieved CBR matches that of the DL-based counterparts.
\end{itemize}

\textit{Channel adaptation study:} The first two represent existing channel adaptation strategies, while the third serves as an upper bound for this study. All three adopt the implicit masking mechanism, so that the comparison isolates channel adaptation from importance awareness.

\begin{itemize}
	\item \textbf{Joint Training}: The backbone is trained jointly over multiple channel characteristics without meta-learning or adapters, and is applied directly at test time without any online update.

	\item \textbf{Joint Training-SA}: Joint training equipped with the SNR adaptation module of~\cite{yang2023swinjscc}, which represents existing channel-adaptive schemes that respond to the average SNR alone.

	\item \textbf{Matched Scheme}: Trained and tested under a fixed small-scale channel and at a fixed SNR, representing the performance upper bound attained when both the channel realization and the operating SNR are known in advance.
\end{itemize}

\subsubsection{Evaluation Metrics}
The widely adopted peak signal-to-noise ratio (PSNR) serves as the reconstruction quality metric. To reduce performance fluctuation, each image is transmitted over at least 10 independent channel realizations, and the reported PSNR is averaged over these realizations.

\subsection{Semantic Recovery Performance}\label{sec:recovery}
This section evaluates the semantic recovery performance of the proposed implicit masking scheme under fixed small-scale channels with varying average SNR. The scheme considered here does not involve meta-learning and is referred to as IMSC.

\subsubsection{PSNR versus SNR across PDP Types}\label{sec:psnr_snr}

\begin{figure*}[!t]
	\centering
	\subfloat[CIFAR-10 dataset, TDL-A channel]{\includegraphics[width=0.31\linewidth]{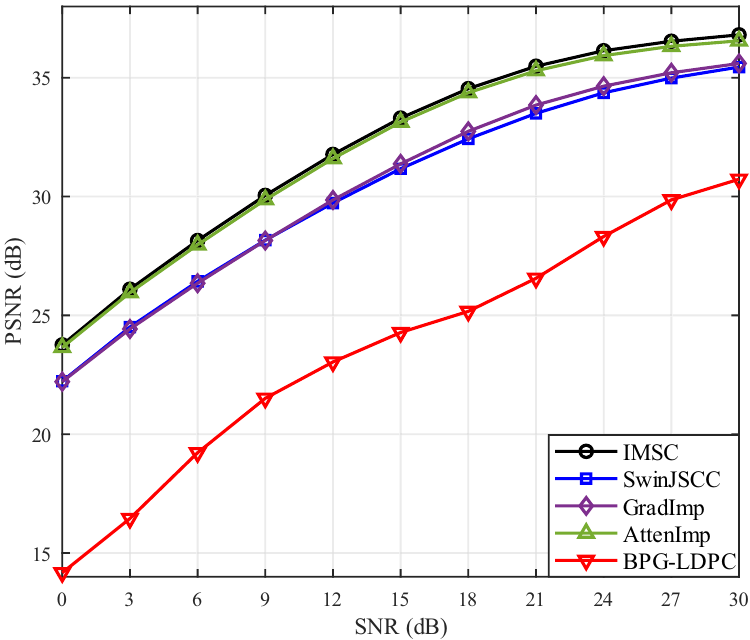}%
		\label{fig7-a}}
	\hfil
	\subfloat[CIFAR-10 dataset, TDL-D channel]{\includegraphics[width=0.31\linewidth]{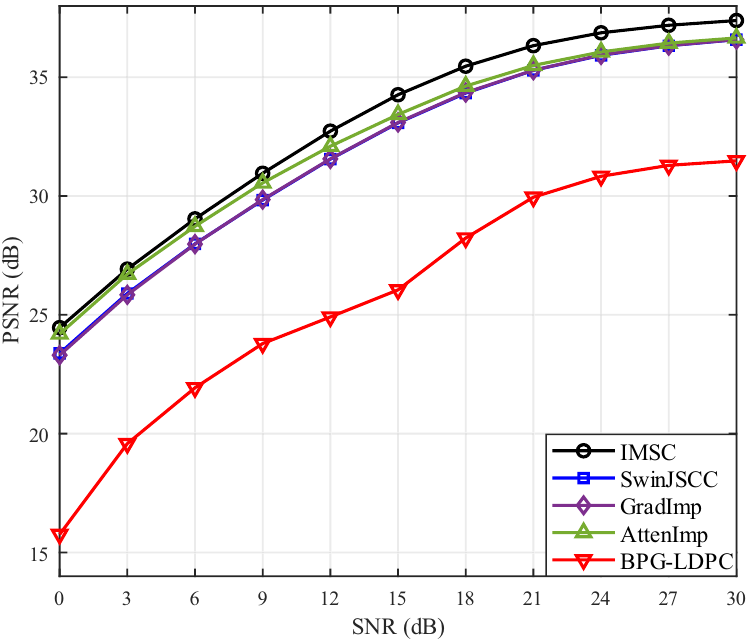}%
		\label{fig7-b}}
	\hfil
	\subfloat[CIFAR-10 dataset, TDL-E channel]{\includegraphics[width=0.31\linewidth]{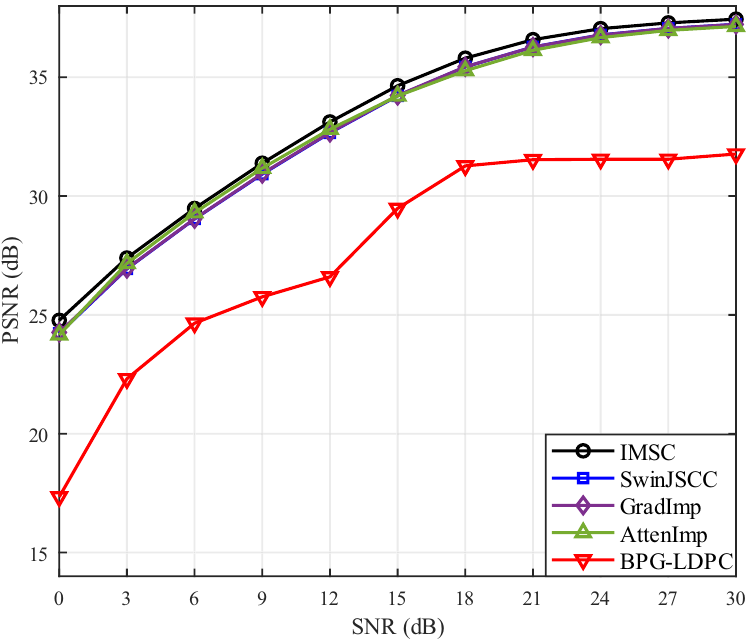}%
		\label{fig7-c}}
	\\
	\subfloat[Kodak dataset, TDL-A channel]{\includegraphics[width=0.31\linewidth]{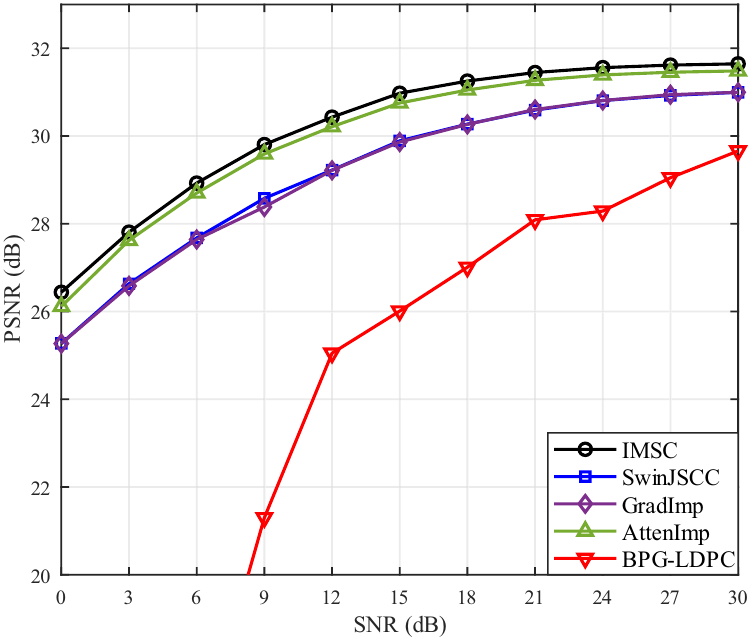}%
		\label{fig7-d}}
	\hfil
	\subfloat[Kodak dataset, TDL-D channel]{\includegraphics[width=0.31\linewidth]{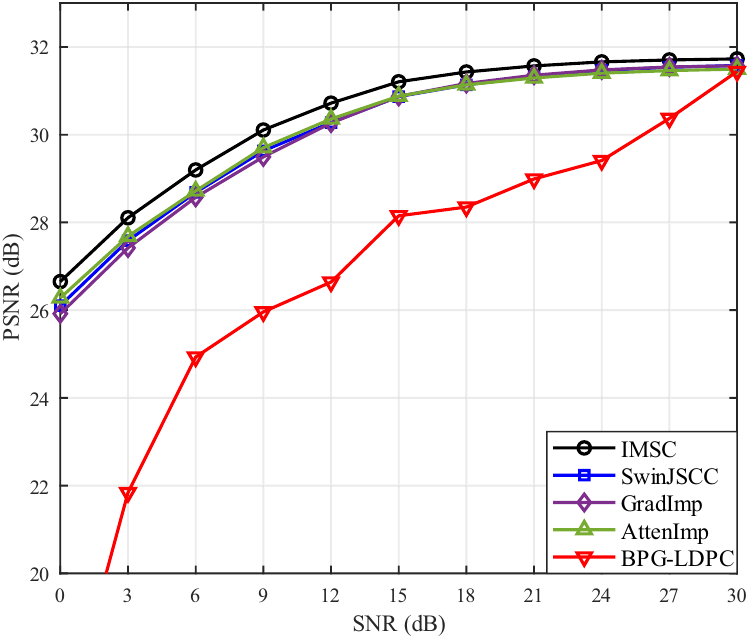}%
		\label{fig7-e}}
	\hfil
	\subfloat[Kodak dataset, TDL-E channel]{\includegraphics[width=0.31\linewidth]{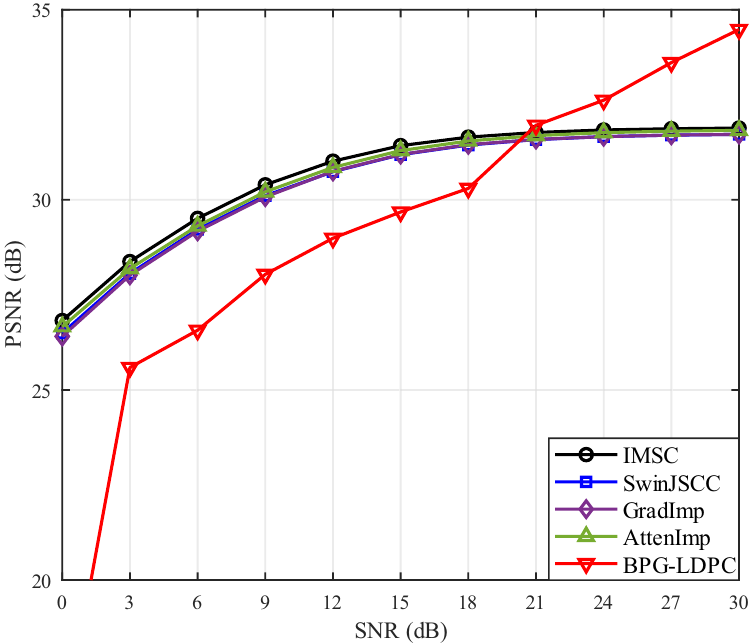}%
		\label{fig7-f}}
	\caption{PSNR versus SNR of IMSC, SwinJSCC, GradImp, AttenImp, and BPG-LDPC under the dataset and channel conditions given in the subcaptions, all with $\sigma_\tau = 1000$~ns and $f_{\rm{m}} = 20$~Hz.}
	\label{fig7}
\end{figure*}

Fig.~\ref{fig7} shows the PSNR of IMSC and the four baselines over the TDL-A, TDL-D, and TDL-E channels, all with $\sigma_\tau = 1000$~ns and $f_{\rm{m}} = 20$~Hz. IMSC attains the highest PSNR among the DL-based schemes across the considered SNR range, which confirms both the effectiveness of the implicit masking mechanism and its generality across different PDP types. AttenImp likewise outperforms SwinJSCC under all considered conditions, confirming the benefit of importance-aware subcarrier mapping for OFDM semantic communication. Notably, despite the additional computation and signaling overhead of its auxiliary attention module, AttenImp stays below IMSC throughout, with a gap of up to 0.8~dB at 15~dB SNR over TDL-D. This suggests that IMSC attains more accurate importance awareness, and hence better semantic recovery performance, at zero overhead. GradImp, by contrast, performs on par with SwinJSCC and never exceeds it, indicating that the gradient magnitude with respect to the MSE loss does not yield an importance ordering useful for subcarrier mapping. GradImp is thus more suitable for task-oriented semantic communication, such as the classification-oriented setting of~\cite{liu2024ofdm}, than for reconstruction-oriented semantic communication.

The dependence on frequency selectivity is evident from the three columns of Fig.~\ref{fig7}. At 0~dB SNR, the gain of IMSC over SwinJSCC decreases from 1.5~dB over TDL-A to 1.1~dB over TDL-D and to 0.6~dB over TDL-E for CIFAR-10, and from 1.2~dB to 0.5~dB and 0.3~dB for Kodak; Section~\ref{sec:selectivity} examines this trend in detail. BPG-LDPC behaves differently: hampered by the cliff effect of LDPC coding at low SNR yet limited only by BPG quantization at high SNR, it approaches the DL-based schemes over the weakly selective TDL-E channel and even surpasses them beyond about 20~dB SNR for Kodak. In the practically relevant low-to-medium SNR range, however, all DL-based schemes retain a substantial advantage over BPG-LDPC.

\subsubsection{Impact of Frequency Selectivity}\label{sec:selectivity}

 \begin{figure}[!t]
	\centering
	\subfloat[CIFAR-10 dataset]{\includegraphics[width=0.49\linewidth]{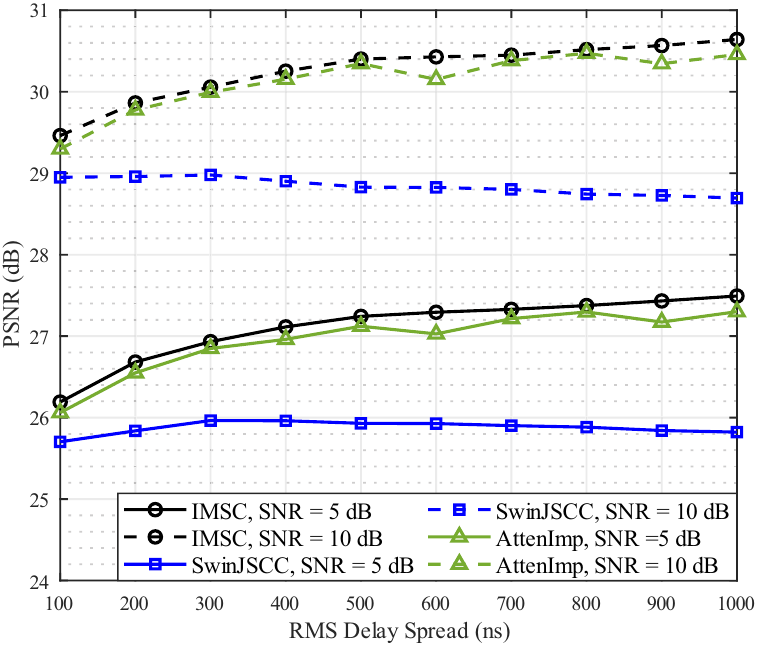}%
		\label{fig8-a}}
	\hfil
	\subfloat[Kodak dataset]{\includegraphics[width=0.49\linewidth]{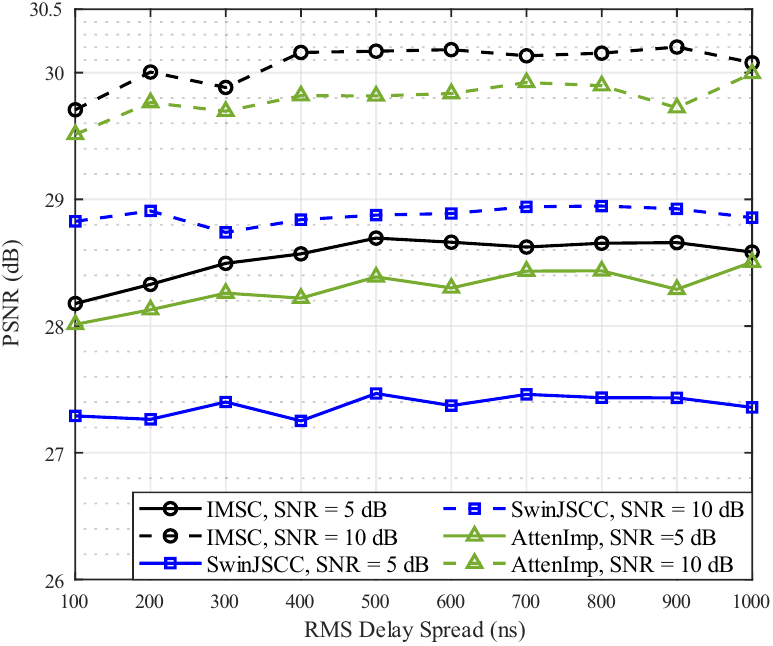}%
		\label{fig8-b}}
	\hfil
	\caption{PSNR versus RMS delay spread $\sigma_\tau$ of IMSC, SwinJSCC, and AttenImp over the TDL-A channel at SNR of 5~dB and 10~dB: (a) CIFAR-10; (b) Kodak.}
	\label{fig8}
\end{figure}

This experiment isolates the effect of frequency selectivity by extending the single point at $\sigma_\tau = 1000$~ns in Fig.~\ref{fig7} into a sweep. Under the TDL-A template, which is the most frequency-selective of the three, $\sigma_\tau$ is varied from 100 to 1000~ns, and the PSNR of IMSC, SwinJSCC, and AttenImp is evaluated at SNR of 5 and 10~dB. As Fig.~\ref{fig8}(a) shows, the two importance-aware schemes and the importance-agnostic SwinJSCC respond to frequency selectivity in opposite ways. The PSNR of IMSC increases monotonically with $\sigma_\tau$, from 29.46~dB to 30.64~dB at 10~dB SNR, and AttenImp follows the same trend, whereas SwinJSCC peaks near $\sigma_\tau = 300$~ns and then declines. The advantage of IMSC over SwinJSCC therefore widens from about 0.5~dB to 1.9~dB at 10~dB SNR, and the same trend holds at 5~dB SNR. This divergence can be attributed to importance awareness. A larger $\sigma_\tau$ reduces the coherence bandwidth and thus widens the disparity among subcarrier channel gains, and a scheme that protects all semantic features equally suffers from the deeper fades without benefiting from the stronger subcarriers. IMSC and AttenImp, by contrast, turn the same disparity into a gain by placing the most important semantic features on the strongest subcarriers, leaving the deeply faded ones to carry the least important features. Fig.~\ref{fig8}(b) shows a weaker version of the same pattern on the Kodak dataset: IMSC still improves with $\sigma_\tau$, whereas SwinJSCC stays essentially flat, so that the advantage of IMSC grows only from about 0.9~dB to 1.2~dB.

\subsection{Fast Channel Adaptation Performance}\label{sec:adaptation}
All adaptation experiments in this section are conducted on CIFAR-10, under channels whose characteristic $\Theta$ changes abruptly across transmission intervals. The meta-training phase samples diverse tasks spanning the dimensions of $\Theta$ defined in~\eqref{eq:Theta}, and the online phase evaluates adaptation under both seen and unseen channel characteristics.

\subsubsection{Necessity of Multi-Dimensional Channel Adaptation}\label{sec:necessity}

\begin{figure}[!t]
	\centering
	\subfloat[$\sigma_\tau$ mismatch]{\includegraphics[width=0.49\linewidth]{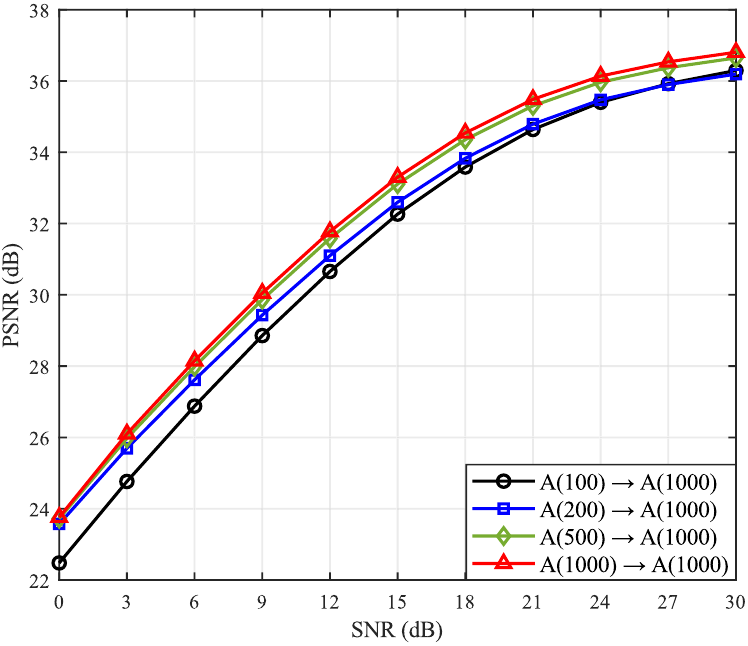}%
		\label{fig9-a}}
	\hfil
	\subfloat[$f_{\rm{m}}$ mismatch]{\includegraphics[width=0.49\linewidth]{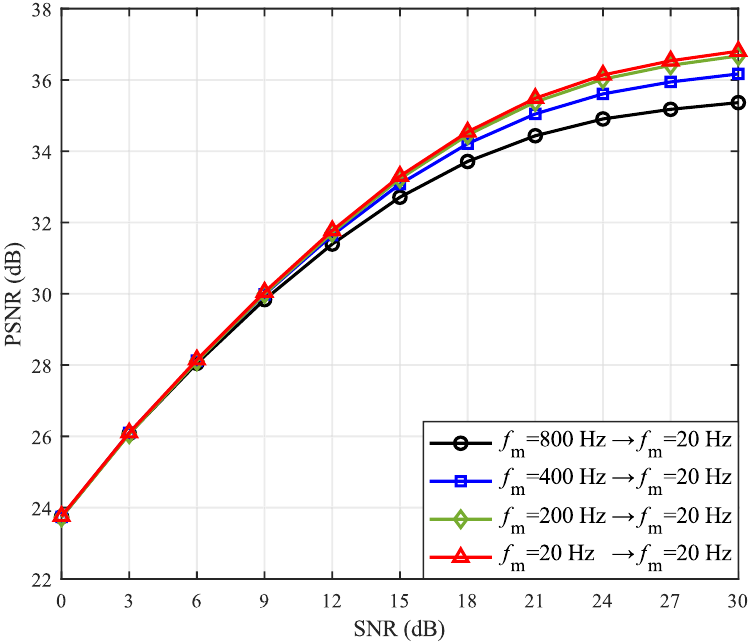}%
		\label{fig9-b}}
	\hfil
	\subfloat[PDP mismatch]{\includegraphics[width=0.49\linewidth]{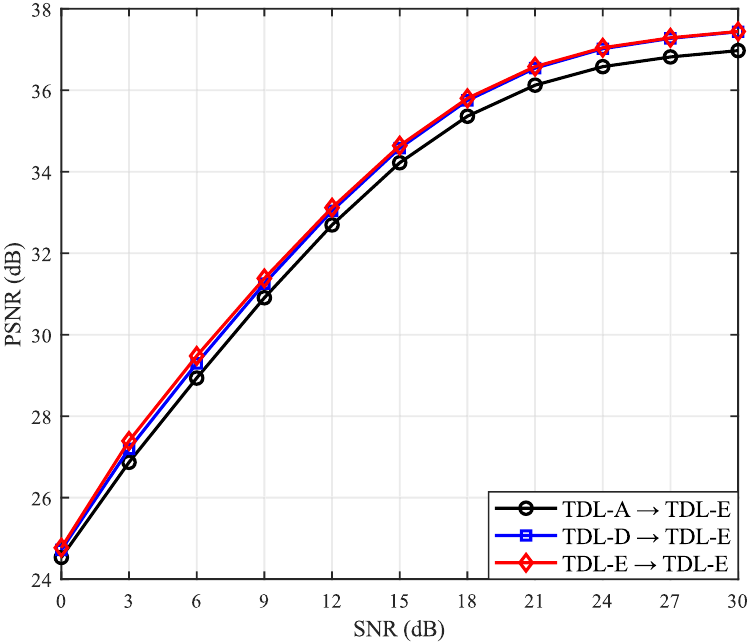}%
		\label{fig9-c}}
	\hfil
	\subfloat[Multi-dimensional mismatch]{\includegraphics[width=0.49\linewidth]{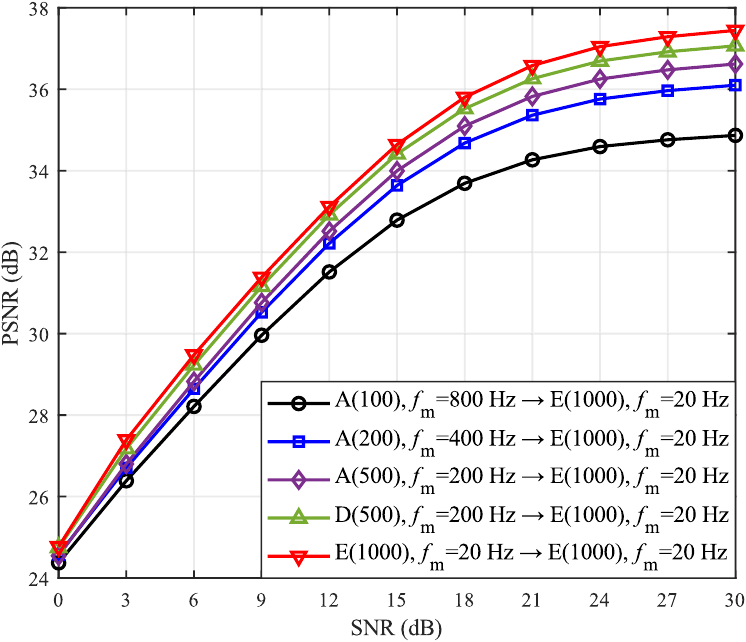}%
		\label{fig9-d}}
	\hfil
	\caption{PSNR versus SNR of IMSC under mismatched small-scale channel characteristics. In the legends, $X \to Y$ denotes training under $X$ and testing under $Y$.}
	\label{fig9}
\end{figure}

This experiment adopts IMSC, the proposed scheme without meta-learning, to quantify the performance loss caused by a mismatch in small-scale channel characteristics. In Fig.~\ref{fig9}(a), models trained under the TDL-A PDP with $\sigma_\tau$ of 100~ns, 200~ns, and 500~ns are tested on a channel with $\sigma_\tau = 1000$~ns, and the larger the training-test mismatch, the lower the PSNR: the gap relative to the reference curve reaches 1.3~dB for $\sigma_\tau = 100$~ns and 0.7~dB for $\sigma_\tau = 200$~ns, whereas $\sigma_\tau = 500$~ns costs at most 0.2~dB. This gap narrows as SNR grows, since frequency selectivity is most damaging in the noise-limited low-SNR regime. Fig.~\ref{fig9}(b) repeats the experiment along the time-selectivity dimension by training at $f_{\rm{m}}$ of 800~Hz, 400~Hz, and 200~Hz and testing at $f_{\rm{m}} = 20$~Hz, where the same trend appears, with gaps of up to 1.4~dB and 0.6~dB for $f_{\rm{m}} = 800$ and $400$~Hz, respectively. By contrast, these gaps widen with SNR, because the phase rotation caused by Doppler spread becomes the dominant error source only once noise has been suppressed. Fig.~\ref{fig9}(c) holds $\sigma_\tau$ and $f_{\rm{m}}$ at 1000~ns and 20~Hz and varies the PDP instead: training on TDL-D and testing on TDL-E costs at most 0.2~dB, whereas training on TDL-A and testing on TDL-E costs up to 0.5~dB, which indicates that the path power distribution carries information that the RMS delay spread alone does not capture. Finally, Fig.~\ref{fig9}(d) lets all three dimensions differ simultaneously, and the loss rises to 2.6~dB, well beyond that of any single dimension. A fixed model therefore degrades substantially once the small-scale channel characteristics change, which motivates the adaptation mechanism evaluated next.

\subsubsection{Fast Adaptation Performance}\label{sec:fastadapt}

\begin{figure}[!t]
	\centering
	\subfloat[TDL-A, $\sigma_\tau = 1000$~ns, $f_{\rm{m}} = 20$~Hz]{\includegraphics[width=0.49\linewidth]{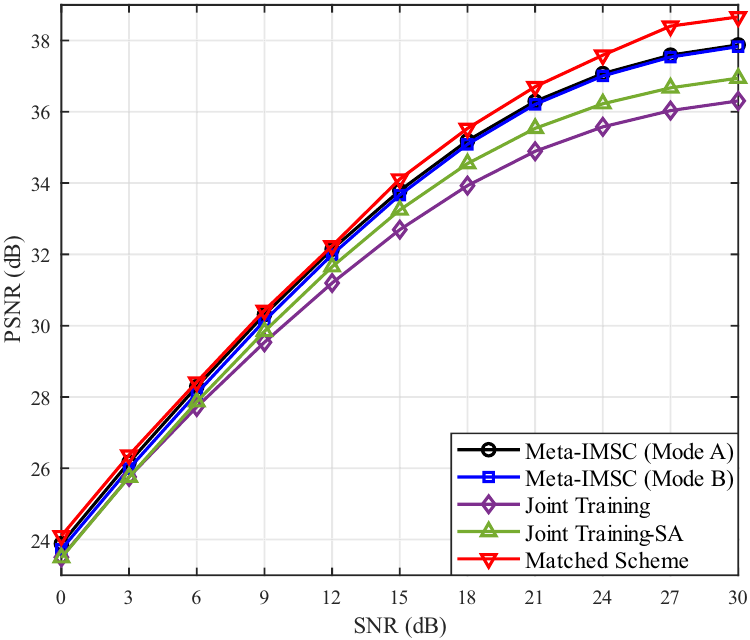}%
		\label{fig10-a}}
	\hfil
	\subfloat[TDL-B, $\sigma_\tau = 1500$~ns, $f_{\rm{m}} = 500$~Hz]{\includegraphics[width=0.49\linewidth]{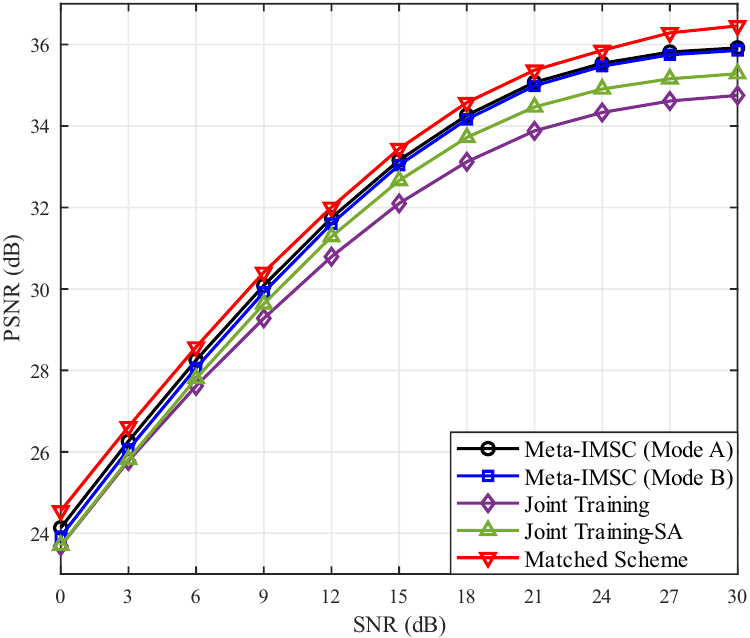}%
		\label{fig10-b}}
	\hfil
	\caption{PSNR versus SNR of Meta-IMSC, Joint Training, Joint Training-SA, and Matched Scheme under a seen channel characteristic in (a) and an unseen one in (b).}
	\label{fig10}
\end{figure}

Fig.~\ref{fig10} evaluates the adaptation performance of Meta-IMSC in the deployment scenario of interest. Once the receiver detects from the pilot signals that the channel characteristics have changed significantly, it loads the stored meta-trained adapters, performs a single online update step on $K = 16$ reference images, and overwrites the adapters currently in use, so that the additional storage overhead is confined to the adapter parameters. Fig.~\ref{fig10}(a) refers to a seen channel characteristic, while Fig.~\ref{fig10}(b) uses the held-out TDL-B template with $\sigma_\tau = 1500$~ns and $f_{\rm{m}} = 500$~Hz, so that its PDP and selectivity parameters all lie outside the meta-training pool.

In Fig.~\ref{fig10}(a), Joint Training, which has to compromise across all the channel characteristics seen during training, stays 0.6 to 2.4~dB below the Matched Scheme over the whole SNR range, and Joint Training-SA improves on it by no more than 0.7~dB, since its SNR adaptation module responds to the average SNR alone and leaves the small-scale characteristics unaddressed. A single update step with only 16 reference images enables Meta-IMSC to recover about three quarters of this gap, leaving a residual of 0.1~dB at 12~dB SNR that grows to 0.8~dB at 27~dB SNR. Mode A is slightly ahead of Mode B, since updating the transmitter-side parameters readjusts the feature-to-subcarrier mapping to the new channel, whereas Mode B dispenses with the gradient feedback; the two modes differ by no more than 0.2~dB, so receiver-only adaptation is already close to sufficient. Fig.~\ref{fig10}(b) shows the same ranking of schemes under the unseen channel characteristic, where the achievable PSNR is lower for every scheme and the residual gap of Meta-IMSC is wider yet much less dependent on SNR, staying between 0.26 and 0.54~dB. Meta-IMSC still removes about 70\% of the gap left by Joint Training, which indicates that the learned adaptation transfers beyond the channel characteristics seen during meta-training. Meta-IMSC therefore adapts rapidly to seen and unseen channels alike, at the cost of a few reference images, one gradient step, and a lightweight adapter.

\subsection{Complexity Analysis}\label{sec:complexity}
Table~\ref{tab:complexity} reports the measured cost of the five schemes on CIFAR-10 at $32 \times 32$ resolution. All measurements were taken on an NVIDIA Tesla V100 GPU with PyTorch 2.5.1, with the runtime measured in inference mode. Runtime is reported per image at a batch size of 16, FLOPs count one multiply-accumulate as two operations, and N/A indicates that the scheme performs no online adaptation.

\begin{table}[tb]
	\caption{Comparisons of model size and computational complexity}
	\label{tab:complexity}
	\centering
	\footnotesize
	\setlength{\tabcolsep}{4pt}
	\begin{tabular}{l c c c c}
		\toprule
		Scheme & \shortstack{Parameters\\(M)} & \shortstack{FLOPs\\(M)} & \shortstack{Runtime\\(ms)} & \shortstack{Online Update\\A/B (ms)} \\
		\midrule
		Meta-IMSC          & 9.389 & 1416.0 & 1.837 & 108.10 / 82.08 \\
		IMSC               & 7.389 & 1248.3 & 0.687 & N/A \\
		AttenImp           & 7.475 & 1251.9 & 0.794 & N/A \\
		Joint Training-SA  & 13.708 & 1533.4 & 0.896 & N/A \\
		Joint Training     & 7.389 & 1248.3 & 0.691 & N/A \\
		\bottomrule
	\end{tabular}
\end{table}

The adapters add 27\% to the parameter count of the frozen backbone and 13\% to its FLOPs, raising the model from 7.389~M to 9.389~M parameters and from 1248.3~M to 1416.0~M FLOPs. When the channel changes, only the adapters are updated: Mode A updates all 24 adapters, 2.00~M parameters in total, whereas Mode B freezes the transmitter-side adapters and updates only the 12 at the receiver, 1.00~M parameters. Joint Training-SA carries 6.32~M trainable parameters, more than three times as many as Mode A, and the highest FLOPs of all five schemes, yet it compensates for the average SNR alone. AttenImp adds only 0.086~M trainable parameters, but that module performs importance awareness alone and is never updated online, so its parameter count is not directly comparable. Runtime, however, does not follow the FLOPs ordering: Meta-IMSC is the slowest scheme at 1.84~ms per image, 2.7 times the bare backbone, while Joint Training-SA performs more FLOPs yet runs in 0.90~ms. The reason is that at $32 \times 32$ the forward pass is a sequence of many small operators bound by kernel launch rather than by arithmetic, since increasing the batch size from 1 to 16 leaves the total forward time essentially unchanged, 11.05~ms against 11.00~ms for IMSC. The 24 adapters multiply this fixed cost per launch, so the 2.7$\times$ factor reflects the small-image regime and should shrink wherever the same operators become compute-bound.

The final column is the one that matters at deployment, where adaptation is triggered only when the channel characteristics change. Its two entries for Meta-IMSC correspond to the transceiver update of Mode A at 108.10~ms and the receiver-only update of Mode B at 82.08~ms, a reduction of 24\%. The forward passes of the two modes are nearly equal, 43.48~ms and 40.06~ms, so the difference lies almost entirely in backpropagation, 64.62~ms against 42.02~ms, where Mode A differentiates through twice as many adapter parameters. Mode B thus attains nearly the same adaptation performance for a quarter less computation and without any gradient feedback to the transmitter, which is consistent with the narrow gap between the two modes in Fig.~\ref{fig10}. A single update step suffices, and only the 2.00~M or 1.00~M adapter parameters need to be stored for each channel scenario, in place of a 9.389~M-parameter copy of the model. The adaptation therefore remains affordable at the receiver.

\section{Conclusion}\label{sec:conclusion}
This paper proposed Meta-IMSC, an implicit masking-enhanced OFDM semantic communication system with meta-learning, which eliminates the auxiliary estimator and the importance-ordering signaling of explicit importance-aware schemes and overcomes the fragility of SNR-only adaptation under small-scale channel dynamics. The proposed mapping places foreground feature rows on high-quality subcarriers according to the relative ranking of subcarrier gains, so that the encoder learns a descending importance order through end-to-end training and importance awareness emerges from the subcarrier mapping itself. A MAML-based framework that freezes the Swin Transformer backbone and meta-learns only the lightweight adapter parameters adapts the model to unseen channel characteristics from 16 reference images in a single gradient step. Simulations over TDL-A, TDL-D, TDL-E, and the held-out TDL-B channels show gains of up to 1.9~dB over SwinJSCC, and a single online update recovers 70\% to 75\% of the gap left by joint training, leaving a residual gap of 0.1 to 0.8~dB to the matched bound. Future work will refine the online update modes for lower adaptation overhead and will study virtual sample augmentation to mitigate overfitting in few-shot fine-tuning.

\bibliographystyle{IEEEtran}
\bibliography{Reference}

\end{document}